\documentclass[%
 reprint,longbibliography,preprintnumbers,
nofootinbib,
 amsmath,amssymb,
 aps,
pre,
]{revtex4-2}
\pdfoutput=1
\usepackage{graphicx}
\usepackage[utf8]{inputenc}
\usepackage{flushend}
\usepackage{dcolumn}
\usepackage{bm}
\usepackage{balance}
\usepackage{booktabs}

\usepackage[pdftex,bookmarks=true,colorlinks,
    linkcolor=blue,urlcolor=blue,citecolor=red]{hyperref}

\usepackage{xcolor} 
\usepackage[normalem]{ulem} %

\usepackage[normalem]{ulem}
\usepackage{mathrsfs}

\usepackage{verbatim}
\usepackage{color,ulem}
\usepackage[english]{babel}

\def\be{\begin{equation}}
\def\ee{\end{equation}}
\def\bea{\begin{eqnarray}}
\def\eea{\end{eqnarray}}

\def\arXiv#1{\href{http://arxiv.org/abs/#1}{arXiv:#1}}
\def\arXiv#1#2{\href{http://arxiv.org/abs/#1}{arXiv:#1}}

\def\doi#1#2{\href{http://doi.org/#1}{#2}}

\usepackage[utf8]{inputenc}

\input Starburst.fd
\newcommand*\initfamily{\usefont{U}{Starburst}{xl}{n}}\initfamily

\makeatletter 
    
\renewcommand\onecolumngrid{
\do@columngrid{one}{\@ne}%
\def\set@footnotewidth{\onecolumngrid}
\def\footnoterule{\kern-6pt\hrule width 1.5in\kern6pt}%
}

\renewcommand\twocolumngrid{
        \def\footnoterule{
        \dimen@\skip\footins\divide\dimen@\thr@@
        \kern-\dimen@\hrule width.5in\kern\dimen@}
        \do@columngrid{mlt}{\tw@}
}%

\makeatother

\newcommand{\beq}{\begin{eqnarray}}
\newcommand{\eeq}{\end{eqnarray}}
\usepackage{amsmath}
\usepackage{tikz}
\usetikzlibrary{decorations.pathmorphing}
\usetikzlibrary{shapes.misc}
\tikzset{cross/.style={cross out, draw=black, minimum size=8*(#1-\pgflinewidth), inner sep=0pt, outer sep=0pt},
cross/.default={1pt}}
\usetikzlibrary{patterns,math}

\allowdisplaybreaks[4]

\begin{document}

\title{\large 
Gapless shear dynamics under explicit translation breaking}
 \author{Yan Liu$^{1,2}$}
 \email{yanliu@buaa.edu.cn}

 \author{Xin-Meng Wu$^{3}$}
 \email{wuxm@shanghaitech.edu.cn}
 
 \affiliation{}
\affiliation{$^{1}$Department of Space Science,
Beihang University, Beijing 100191, China}
\affiliation{$^{2}$Peng Huanwu Collaborative Center for Research and Education, Beihang University, Beijing 100191, China}
\affiliation{$^{3}$School of Physical Science and Technology, ShanghaiTech University, Shanghai 201210, China}

\begin{abstract}
Explicit translation breaking is generally expected to relax momentum and gap the shear mode. We show that it can instead turn shear subdiffusion into diffusion without opening a gap. Within a Newton–Cartan (NC) effective theory for fluids without boost symmetry, a dynamical $U(1)$ gauge field induces a singular $k^{-2}$ contribution to the static transverse momentum susceptibility. Local drag thus changes the shear dispersion from $\omega\propto-ik^4$ to $\omega\propto-ik^2$. The surviving gapless mode transports momentum vorticity, which obeys a local conservation law even when translations are explicitly broken. We independently recover these scaling laws in an Einstein–Maxwell–dilaton model of Lifshitz holography with linear axions. Both descriptions also predict thermal diffusion in the longitudinal channel. Together, these results support the low-energy equivalence between the NC effective theory and Lifshitz holography. 
\end{abstract}

\maketitle

\noindent

{\em Introduction.}--
Translation symmetry and its breaking provide a standard framework for understanding transport and collective modes in fluids \cite{Davison:2014lua,Baggioli:2022pyb, Zaanen:2015oix, Hartnoll:2016apf}.
Translationally invariant fluids ordinarily support a gapless shear  mode that transports momentum. Weak explicit translation breaking typically leads to momentum relaxation and shifts the homogeneous momentum pole to $\omega=-i\Gamma$, opening a gap in the shear mode. 
Does explicit translation breaking necessarily open a shear gap? 

Fluids without boost symmetry provide a natural setting to address this question, since the relation between momentum density and fluid velocity is no longer constrained by Lorentzian or Galilean boosts. Such systems arise in a wide range of physical settings \cite{Zaanen:2015oix,Hartnoll:2016apf}, including lattice systems, fluids moving through a background medium, and many quantum critical systems with Lifshitz scaling \cite{deBoer:2020xlc}. This distinction is particularly important for momentum relaxation, since drag force acts on the fluid velocity, while the relaxation rate depends on the momentum carried by the flow.

The hydrodynamics of such fluids can be formulated using Newton--Cartan (NC) geometric data \cite{Son:2013rqa,Geracie:2014nka} without imposing local Galilean boost symmetry, known as Aristotelian geometry
\cite{deBoer:2020xlc,Penrose:1968ar}.
A complementary approach is provided by Lifshitz holography 
\cite{Kachru:2008yh,Taylor:2008tg,Ross:2009ar,Ross:2011gu,Christensen:2013rfa,Christensen:2013lma,Hartong:2014pma,Taylor:2015glc,Eling:2014saa,Davison:2016auk,Bergshoeff:2014uea,Chemissany:2014xsa,Baggio:2011cp,Mann:2011hg,Kiritsis:2015doa} to study the strongly coupled non-boost invariant systems.
Interestingly, systems with the same spacetime symmetries can exhibit qualitatively different shear dynamics. 
Conventional shear diffusion, $\omega\propto-ik^2$, is found both in hydrodynamics on NC geometry \cite{deBoer:2020xlc,deBoer:2017abi} and in Einstein--Proca Lifshitz holography \cite{Andrade:2022irg}.
By contrast, Einstein--Maxwell--dilaton (EMD) Lifshitz holography exhibits shear subdiffusion, $\omega\propto -ik^4$ \cite{Andrade:2022irg,Liu:2026ggj}.

A clue to this difference comes from relativistic magnetohydrodynamics (MHD)
\cite{Forcella:2014gca,Hernandez:2017mch,Grozdanov:2016tdf,Grozdanov:2017kyl,Ahn:2022azl}, where the coupling of fluid motion to dynamical electromagnetic fields can also give rise to shear subdiffusion at finite charge density \cite{Hernandez:2017mch,Ahn:2022azl}. Motivated by this analogy, we consider fluids without boost symmetry coupled to a dynamical $U(1)$ gauge field, which we refer to as \emph{boostless plasmas}.
In these systems, momentum density and energy flux are independent responses, unconstrained by a boost Ward identity. 

In this work, we investigate the origin of shear subdiffusion and its fate under explicit translation breaking in boostless plasmas.
We develop an effective field theory (EFT) in NC geometry and establish a correspondence between this EFT and EMD--axion Lifshitz holography, in the low-energy limit. 

\vspace{5pt}
\textit{
Conventional momentum relaxation.}-- 
In relativistic and Galilean fluids, transverse momentum conservation gives 
$
\partial_tP_y+\partial_x\pi_{xy}=0,
$ 
where $P_y$ is the transverse momentum density and $\pi_{xy}$ is the corresponding momentum flux.
At long wavelengths, the constitutive relations take the form 
\bea
P_y&=\chi_{P_yP_y}\,v_y,\qquad \pi_{xy}=-\eta\,\partial_xv_y.
\eea
The static momentum susceptibility $\chi_{P_yP_y}=\epsilon+p$ in relativistic fluids while $\chi_{P_yP_y}=\rho$ in Galilean fluids. 
These relations give shear diffusion, 
\begin{equation}
\omega=-iD_\eta k^2+\mathcal{O}(k^4),
\end{equation}
with diffusion constant $D_\eta=\eta/\chi_{P_yP_y}$ \cite{diffusion-review,Baggioli:2022pyb}.

Explicit translation breaking modifies this picture by allowing momentum to dissipate into the background \cite{Baggioli:2022pyb}.
At long wavelengths, the momentum equation acquires a drag force, 
\bea
\label{eq:conser-broken}
\partial_tP_y+\partial_x\pi_{xy}=f_y\,.
\eea 
In the low-frequency limit, 
the drag force is linear in the velocity, i.e. $f_y=-\gamma v_y$, where  $\gamma\geq0$ is the drag  coefficient. 
For a finite static momentum susceptibility and weak drag $\gamma>0$, the shear mode becomes gapped. 
To leading order in drag,
\begin{equation}
\omega=-i\Gamma-iD_\eta k^2+\mathcal{O}(k^4),
\end{equation}
where $\Gamma=\gamma/\chi_{P_yP_y}$ is the momentum relaxation rate. 

\vspace{5pt}
\noindent
\textit{A counterexample.} --
The above conclusion relies on a finite static momentum susceptibility. Consider instead
\begin{equation}
\chi_{PP}(0,k)=\frac{\mathcal{X}}{k^2}+\mathcal{O}(k^0)\,,
\end{equation}
where $\mathcal{X}>0$. 
We assume that the drag force remains linear in the fluid velocity $f_y=-\gamma v_y$, with $\gamma>0$. 
However, the relation between momentum density and velocity now implies
\bea
f_y=\frac{\gamma}{\mathcal{X}}\partial^2_x P_y\, 
\eea
at leading order in spatial gradients. 
Consequently, Eq.~\eqref{eq:conser-broken} can be rewritten as 
$\partial_tP_y+\partial_x\big(\pi_{xy}-\frac{\gamma}{\mathcal{X}}\partial_xP_y\big)=0$. 
The drag thus takes a gradient form in the soft 
sector at $k\neq 0$, even though microscopic momentum
is not conserved. The leading shear dispersion is 
\begin{equation}
\label{Eqgapless}
\omega=
\begin{cases}
-iD_4 k^4+\mathcal{O}(k^6)\,,& \gamma=0\,,\\[3pt]
-iD_2 k^2+\mathcal{O}(k^4)\,,& \gamma>0\,,
\end{cases}
\end{equation}
where $D_2=\gamma/\mathcal{X}$ for finite drag
and $D_4=\eta/\mathcal{X}$ in the translation invariant limit. 

In ordinary relativistic and Galilean fluids, boost symmetry relates the mechanical momentum susceptibility to the enthalpy and mass densities, respectively. Additional dynamical fields can modify the momentum response measured by a geometric source. In particular, an unscreened gauge field can contribute a singular transverse susceptibility even when the mechanical momentum susceptibility remains finite. We now construct an effective theory that realizes this mechanism in a fluid without boost symmetry.

\vspace{5pt} 
\textit{Non-boost invariant fluids in Newton-Cartan geometry.} --
We use NC geometry with a clock one-form $\tau_\mu$ and spatial coframes $e_\mu{}^i$, 
without imposing Galilean boost symmetry. 
The dual frame consists of the vectors $(v^\mu,e_i{}^\mu)$ satisfying
\begin{equation}
\begin{aligned}
\tau_\mu v^\mu&=1,& e_\mu{}^i v^\mu&=0,\\
\tau_\mu e_i{}^\mu&=0,& e_\mu{}^j e_i{}^\mu&=\delta_i{}^j.
\end{aligned}
\end{equation}
This geometry of absolute spacetime is called Aristotelian geometry \cite{Penrose:1968ar,deBoer:2020xlc}. 
The vector $v^\mu$ 
varies with coframe perturbations. 
In the absence of boost invariance, the fluid velocity $U^\mu$, normalized by $\tau_\mu U^\mu=1$, independently specifies the local thermal evolution direction through $\beta^\mu=U^\mu/T$ and need not coincide with $v^\mu$.

To probe the momentum response, we introduce momentum sources $s_{P_i}(t,\mathbf x)$ with $i=x,y$, 
and consider
\begin{equation}
\begin{gathered}
\tau=dt,\quad e^x=dx+s_{P_x}dt,\quad e^y=dy+s_{P_y}dt,\\
U^\mu=(1,u_x,u_y),\qquad v^\mu=(1,-s_{P_x},-s_{P_y}).
\end{gathered}
\end{equation}
Here the component order is $(t,x,y)$. The static reference state has $\bar U^\mu=(1,0,0)$. Here $u_i$ denotes the coordinate fluid-velocity fluctuation about this state, whereas $v_i=e_\mu{}^iU^\mu=u_i+s_{P_i}$ is its spatial coframe component.

For fluids with particle conservation, we introduce a $U(1)$ connection as $a=a_0\tau+a_ie^i$, with coordinate components
\begin{equation}
\mathfrak{a}_\mu=(\mathfrak{a}_t,\mathfrak{a}_x,\mathfrak{a}_y)=(a_0+s_{P_i}a_i,a_x,a_y).
\end{equation}
We work in a fixed thermal gauge\textcolor{blue}{\footnote{Under $\mathfrak{a}_\mu\to\mathfrak{a}_\mu+\partial_\mu\alpha$, the thermal gauge parameter $\Lambda_\beta\to\Lambda_\beta-\beta^\mu\partial_\mu\alpha$ and the gauge-invariant thermal combination is $U^\mu\mathfrak{a}_\mu+T\Lambda_\beta$. We choose the thermal gauge convention $\Lambda_\beta=0$.}}  
and define the thermal chemical potential along the thermal direction, by
\begin{equation}
\textcolor{black}{\mu_{\rm th}\equiv U^\mu\mathfrak{a}_\mu=a_0+v_i a_i=\bar\mu_{\rm th}+\varphi+v_i a_i.}
\end{equation}  
For a system at finite particle density, $a_0=\bar\mu_{\rm th}+\varphi$, where $\bar\mu_{\rm th}$ is the homogeneous background chemical potential, and $\varphi$ is its first order fluctuation $\varphi=\delta\mu_{\rm th}^{(1)}$. 
The mixed terms $v_{i}a_i$ couple the spatial coframe component to the internal gauge field. Although they are second order in fluctuations, they contribute to the quadratic free energy and are essential for generating the momentum response induced by the dynamical gauge field, as shown below in Eq.~\eqref{momentumgauge}.
For a complete formulation of the EFT, see App. \ref{app:eft}. 

\vspace{5pt} 
\textit{Dynamical gauge field and translation breaking.} -- 
Unlike the geometric sources, which are treated as external probes,  
we treat $\varphi(t,\mathbf x)$ and $a_i(t,\mathbf x)$ as internal dynamical fields \cite{Hernandez:2017mch} in our description of boostless plasmas. The low-energy quadratic effective action $I^{(2)}$ contains both the thermodynamic response of the fluid and the dynamics of the gauge field  
\begin{equation}
\label{2ndaction}
I^{(2)}=I_{\rm ex}^{(2)}+\int dt\,d^2x\left[\frac{\vartheta}{2}F_{ti}F_{ti}-\frac{\kappa}{2}F_{xy}^2\right]+I_{{\rm diss}}^{(2)},
\end{equation}
where
$F_{\mu\nu}=\partial_\mu\mathfrak a_\nu-\partial_\nu\mathfrak a_\mu$. 
Here $I_{\rm ex}^{(2)}$ contains the quadratic pressure terms and the coupling to a compensating background, while $I_{\rm diss}^{(2)}$ accounts for dissipation. We vary the coframe at fixed thermal vector and fixed frame components of the connection. 
For this coframe at fixed reference temperature, $e=1$ and the scalar part of the local thermal potential expands as
\begin{equation}
e\,p=\bar p+\bar n_q\varphi+\frac{\chi_{qq}}{2}\varphi^2+\bar n_q(u_i+s_{P_i})a_i+\mathcal{O}(\delta^3),
\end{equation}
where the particle density $\bar n_q\equiv (\partial p/\partial\mu_{\rm th})_b$, and particle susceptibility $\chi_{qq}\equiv (\partial n_q/\partial\mu_{\rm th})_b$ are 
evaluated around equilibrium $(\bar T,\bar\mu_{\rm th})$. 
Here $\mathcal{O}(\delta^3)$  denotes terms of cubic and higher order in fluctuations.
Varying the geometric momentum source in Eq.~\eqref{2ndaction} at fixed intrinsic fields and fluid variables defines the momentum fluctuations,
\begin{equation}
\label{momentumgauge}
P_i=\left.\frac{\delta I^{(2)}}{\delta s_{P_i}}\right|_{(\bar T,\bar\mu_{\rm th})}=\bar n_qa_i.
\end{equation}

Eq.~\eqref{momentumgauge} defines a gauge-dependent momentum, since under $a_i\to a_i+\partial_i\alpha$ it transforms as $P_i\to P_i+\bar n_q\partial_i\alpha$.
However, at nonzero wavevector, this ambiguity is purely longitudinal.
The transverse projection $P_i^T=(\delta_{ij}-k_i k_j/k^2)P_j=\bar n_q a_i^T$ is therefore gauge invariant.

We choose wavevector $\mathbf k=k\hat x$ and focus on the transverse channel, setting $u_x=s_{P_x}=0$. 
The dissipation effects are specified by the Rayleigh functional,
\begin{equation}
I_{{\rm diss},T}^{(2)}[u_y,F_{ty}]
=\frac12\int d^2x\left[
\eta(\partial_xu_y)^2+\gamma u_y^2+\sigma F_{ty}^2\right],
\end{equation}
with $\eta\geq0$ the shear viscosity, $\sigma\geq0$ the Ohmic coefficient, and $\gamma=\lambda_\psi b^2\geq0$ the bare axion drag coefficient associated with linear axion sources Eq.~\eqref{si:nc-axion-operator-response}. The derivatives of this functional give 
\bea
\pi_{xy}=-\eta\partial_xu_y,~~f_y=-\gamma u_y.
\eea

The transverse connection equation, obtained from the Lagrange--Rayleigh equation for $a_y$, then gives 
\begin{equation}
u_y\simeq-\frac{\partial_x^2P_y}{\mathcal X}-s_{P_y}
+\frac{\sigma}{\bar n_q^2}\,\partial_tP_y,
\end{equation}
as in Eq.~\eqref{si:nc-axion-slow-closure}, with the $\sigma$ term arising from the Ohmic Rayleigh variation. The momentum balance $\partial_tP_y=-(\gamma-\eta\partial_x^2)u_y$ suggests the definition of the effective drag force 
\begin{equation}
\begin{aligned}
\tilde{\gamma}_{\rm eff}(k)=
\frac{\tilde{\gamma}(k)}{1+\sigma\tilde{\gamma}(k)/\bar n_q^2},~~~~\tilde{\gamma}(k)&=\gamma+\eta k^2,
\end{aligned}
\end{equation}
and $\gamma_{\rm eff}\equiv\tilde{\gamma}_{\rm eff}(0)=\gamma/(1+\sigma\gamma/\bar n_q^2)$. The effective drag combines bare drag and Ohmic relaxation after eliminating $u_y$. Eliminating $u_y$ and taking fluctuations proportional to $e^{-i\omega t+ikx}$, we obtain the transverse momentum equation
\begin{equation}
\begin{aligned}
-i\omega P_y(\omega,k)=-\tilde{\gamma}_{\rm eff}(k)\left[\frac{k^2}{\mathcal X}P_y(\omega,k)-s_{P_y}(\omega,k)\right].
\end{aligned}
\end{equation}
The retarded momentum response is
\begin{equation}
\chi^R_{P_yP_y}(\omega,k)
=\frac{\delta P_y}{\delta s_{P_y}}
=\frac{\tilde{\gamma}_{\rm eff}(k)}{-i\omega+\tilde{\gamma}_{\rm eff}(k)k^2/\mathcal X}.
\end{equation}

Its pole gives the gapless shear behavior of Eq.~\eqref{Eqgapless}, with $D_4=\eta/\mathcal X$ at $\gamma=0$ and $D_2=\gamma_{\rm eff}/\mathcal X=\kappa/(\sigma+\bar n_q^2/\gamma)$ at fixed $\gamma>0$. Thus finite drag produces diffusion rather than a gap.
At fixed nonzero $k$ with $\tilde{\gamma}(k)>0$, the effective drag cancels and the static response is
\begin{equation}
\chi_{P_yP_y}(0,k)=\frac{\mathcal X}{k^2}=\frac{\bar n_q^2}{\kappa k^2}.
\end{equation}
This singular susceptibility keeps the shear mode gapless even under momentum relaxation, as a result of the magnetic stiffness of the dynamical gauge field. A similar divergence occurs in dipole-conserving fluids \cite{Glodkowski:2022xje,Glorioso:2023chm}, but it arises from the global dipole shift symmetry. 
The magnetic stiffness is a transverse effect and it is irrelevant in the longitudinal channel, where energy current relaxation leaves thermal diffusion as the only gapless mode (see \ref{app:thermaldiffusion}).

Finally, we examine the transport of momentum in the absence of external sources, 
$s_{P_y}=0$. The momentum-gauge relation Eq.~\eqref{momentumgauge} identifies the momentum vorticity
\begin{equation}
\Omega_P=\partial_xP_y=\bar n_qF_{xy}.
\end{equation}
The Bianchi identity $\partial_tF_{xy}-\partial_xF_{ty}=0$ then leads to a continuity equation
\begin{equation}
\begin{aligned}
\partial_t\Omega_P+\partial_xj_\Omega^x&=0,
\end{aligned}
\end{equation}
with the gauge-invariant vorticity current $j_\Omega^x\equiv -\bar n_qF_{ty}$. 
In the low energy limit, the vorticity current obeys the constitutive relation 
\bea 
j_\Omega^x
=-D_2\partial_x\Omega_P+D_4\partial_x^3\Omega_P. 
\eea 
Thus, the gauge-field dynamics transports
momentum vorticity $\Omega_P$, 
rather than the momentum density itself. The integrated vorticity $Q_\Omega=\int d^2x\,\Omega_P$ is conserved when the vorticity boundary flux vanishes, even though translation symmetry is explicitly broken. 
An independent deformation of the EFT is provided by magnetic screening, which regularizes the static susceptibility to $\chi_{P_yP_y}(0,k)=\mathcal X/(k^2+m_M^2)$.
Interestingly, either magnetic screening or momentum dissipation alone converts shear subdiffusion into diffusion. Within this minimal EFT, their coexistence opens a shear gap $\Gamma=\gamma m_M^2/\mathcal X$ (see \ref{app:screening}).

\vspace{5pt}
\textit{Fluids from the EMD-axion Lifshitz holography.} -- We now demonstrate a holographic realization of the above NC effective theory using a  four-dimensional EMD--axion model \cite{Langley:2018msz}, whose boundary theory is a $2+1$-dimensional non-boost-invariant NC field theory:
\begin{equation}\label{emdBulkAction}
S=\int d^4x\sqrt{-g}\left[R-2\Lambda-\frac{e^{2\phi/\nu}}4F^2-\frac{(\partial\phi)^2}{2}-\frac{e^{\nu\phi}}{2}(\partial\psi_I)^2\right],\nonumber
\end{equation}
where repeated $I=1,2$ is summed, $F=dA$, $\nu=\sqrt{z-1}$, and $2\Lambda=-(z+1)(z+2)$. 
The homogeneous, isotropic black-brane background is
\begin{equation}\label{emdLifshitzMetric}
ds^2=-r^{2z}f\,dt^2+\frac{dr^2}{r^2f}+r^2(dx^2+dy^2),
\end{equation}
with
\begin{equation}
\begin{aligned}
\label{emdLifshitzFields}
f&=1-\frac{M}{r^{z+2}}+\frac{b^2}{2(z-2)r^{2z}}, &A_t&=\frac{q}{z+2}\left(r^{z+2}-r_h^{z+2}\right), \nonumber\\
\phi&=-2\nu\ln r,&\psi_1&=bx, ~~~~\psi_2=by,
\end{aligned}
\end{equation}
Here $q=\nu\sqrt{2(z+2)}$, $M$ is fixed by $f(r_h)=0$, and the temperature is $T=r_h^z[z+2-b^2/(2r_h^{2z})]/(4\pi)$. The linear axion sources $b$ explicitly break spatial translations while preserving homogeneity and isotropy of the background. Accordingly, the radial Einstein constraint equation gives the boundary momentum Ward identity 
\bea
\partial_tP_y+\partial_x\pi^x{}_y=b\mathcal O_2,
\eea
where $\mathcal O_2$ is the boundary operator dual to $\psi_2$ and $b\mathcal O_2$ 
is the force density exerted by the background \cite{Andrade:2013gsa}.

We focus on $1<z<2$ and consider transverse fluctuations $(h_{ty},h_{xy},A_y,\psi_y)$ with Fourier dependence $e^{-i\omega t+ikx}$. We set the sources of energy-flux, axion and shear-stress to zero and retain only the momentum source, $e^y=dy+s_{P_y}dt$.

The background electric flux $q$ couples the transverse gauge and metric fluctuations in the linearized Einstein--Maxwell equations. Consequently,  the holographic momentum density is obtained from the following mixed radial combination
\begin{equation}\label{emdMixedMomentum}
P_y=\left.\lim_{r\to\infty}\left(r^{5-z}H^{\prime}+qA_y\right)\right|_{\mathrm{Ren}},\qquad H=\frac{h_{ty}}{r^2}.
\end{equation}
Let $a_y$ denote the $r^0$ boundary coefficient of $A_y$. The asymptotic coupled equations then give the renormalized momentum response \cite{Kiritsis:2015doa, Liu:2026ggj}
\begin{equation}\label{emdMomentumGauge}
P_y(\omega,k)=q\,a_y(\omega,k).
\end{equation}
This relation holds at finite $\omega, k$ under the subtraction prescription specified in \ref{app:momentumgauge}. It reproduces the NC identification $P_y=\bar n_q a_y$ with $\bar n_q=q$.

We next determine the static response of $a_y$ to the momentum source $s_{P_y}$ by setting $\omega=0$. 
Integrating the static Maxwell equation from the regular horizon to the boundary gives
\begin{equation}\label{emdStaticGaugeSource}
q\,s_{P_y}(k)=k^2\int_{r_h}^{\infty}dr\,r^{z-7}A_y(r;0,k).
\end{equation}
This identity is exact at finite $k$. On the regular branch normalized at fixed $a_y$, the radial profile approaches $A_y=a_y$ in the long-wavelength limit $k/r_h\to0$, as shown in \ref{app:gaugevielbein}. Hence, at leading order in the  gradient expansion,
\begin{equation}
\label{emdStaticStiffness}
\begin{aligned}
\kappa_{\rm EMD}k^2a_y=q\,s_{P_y},~~
\kappa_{\rm EMD}=\frac{r_h^{z-6}}{6-z}.
\end{aligned}
\end{equation}
This is precisely the static stationarity equation of the NC effective theory, identifying the magnetic stiffness $\kappa=\kappa_{\rm EMD}$. Combining it with Eq.~\eqref{emdMomentumGauge} yields
\begin{equation}\label{emdStaticSusceptibility}
\chi_{P_yP_y}(0,k)=\frac{q^2}{\kappa_{\rm EMD}k^2}+\mathcal{O}(k^0).
\end{equation} 
{\color{black}The physical origin of this singular momentum response lies in the coupling of the unscreened dynamical gauge
field to the supporting charge flux, whose frame components
are fixed by the Lifshitz boundary conditions
(see \ref{sec:emd-axion}).}

\vspace{5pt}
\textit{Hydrodynamic modes and the NC--holographic correspondence.}
-- We further verify the correspondence between the EMD--axion Lifshitz holography and the NC effective theory by comparing their hydrodynamic modes \cite{Policastro:2002se,Kovtun:2005ev} and transport coefficients.
 
\begin{figure}[h!]
\begin{center}
\includegraphics[width=0.4\textwidth]{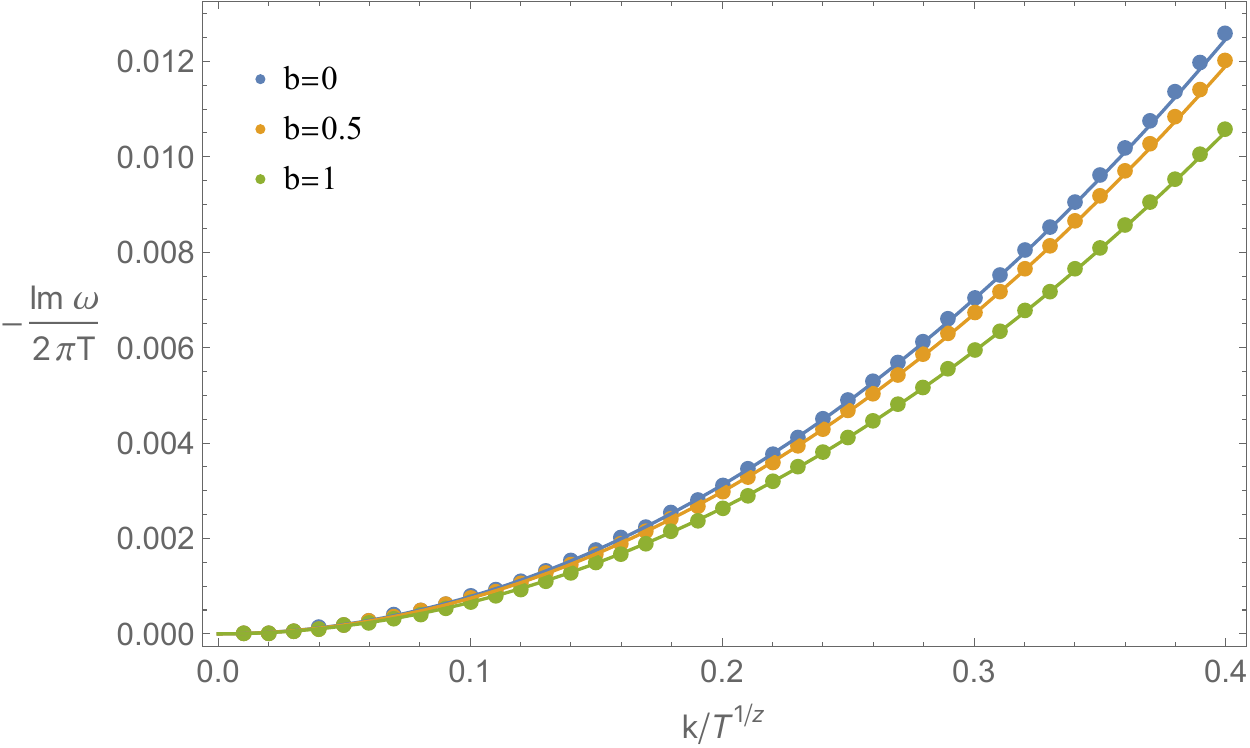}\\[0.6em]
\includegraphics[width=0.4\textwidth]{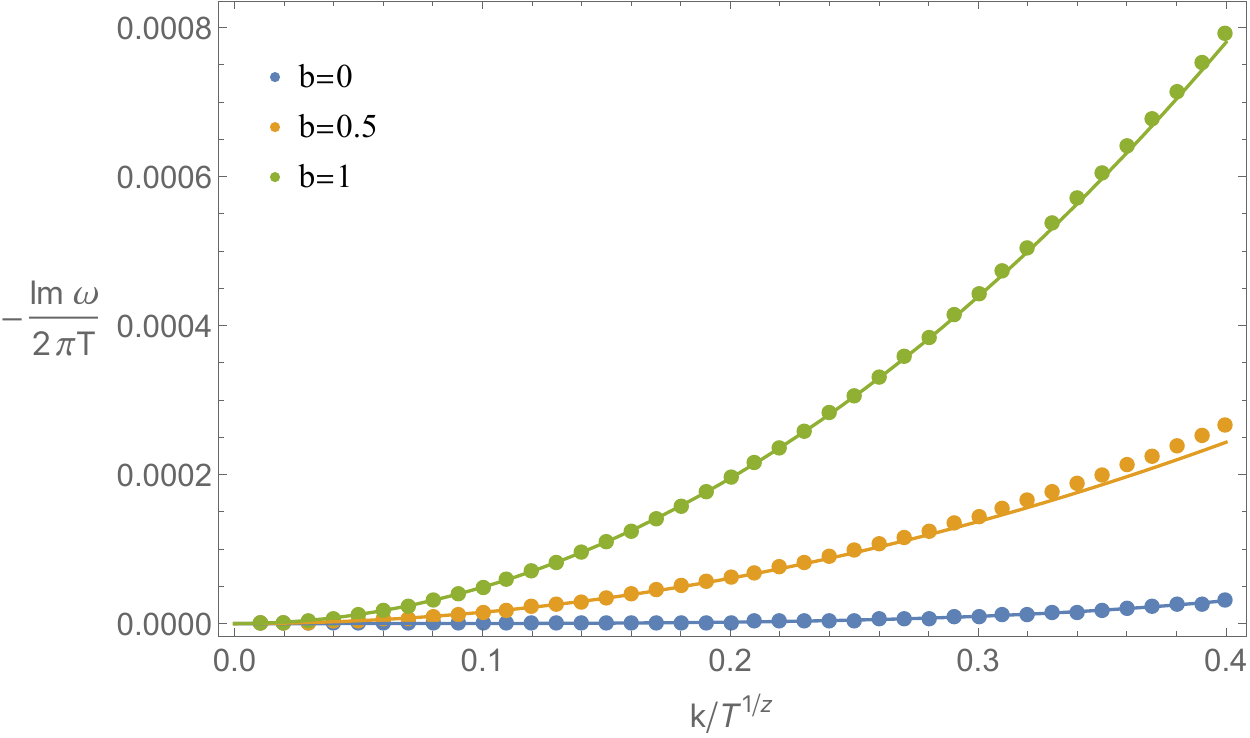}
\end{center}
\caption{\small Gapless quasinormal modes of the EMD--axion holographic model at $z=3/2$ with $b=0,0.5,1$, where dots and lines represent numerical and analytical results, respectively. {\em Top:} Longitudinal thermal diffusion. {\em Bottom:} Transverse subdiffusion ($\omega\propto-ik^4$) at $b=0$ and diffusion ($\omega\propto-ik^2$) at $b>0$. 
}
\label{fig:thermaldiffusion}
\end{figure}

In the longitudinal channel, the NC EFT shows that energy transport decouples from momentum dynamics in the boostless plasma. 
Although particle density/flux contribute to the energy density/flux, the particle sector obeys 
its own conservation equation. 
Consequently, the longitudinal low-energy dynamics is governed by  heat diffusion, $c_V\partial_t\delta T-\kappa_T\nabla^2\delta T=0$, 
rather than a coupled propagating energy--momentum mode. 
The corresponding thermal diffusion mode, shown in the top panel of Fig.~\ref{fig:thermaldiffusion}, is 
\begin{equation}
\label{emdHydroThermalMatch}
\begin{aligned}
\omega_\parallel=-iD_Tk^2+\mathcal{O}(k^4),~~
D_T=\frac{\kappa_T}{c_V}.
\end{aligned}
\end{equation}
Here $c_V$ is the heat capacity and $\kappa_T$ is the thermal conductivity, both computed holographically \cite{Donos:2014cya,Langley:2018msz}. 

In the transverse channel, the NC EFT predicts subdiffusive momentum dynamics when momentum is conserved ($b=0$), while explicit translation breaking ($b>0$ ) restores ordinary diffusion without opening a gap. This prediction is confirmed by the holographic quasinormal modes, 
as shown in the bottom panel in Fig. \ref{fig:thermaldiffusion} where
\begin{equation}
\label{emdHydroTransverseMatch}
\begin{aligned}
\omega_\perp&=
\begin{cases}
-iD_4k^4+\mathcal{O}(k^6), & b=0,\\
-iD_2(b)k^2+\mathcal{O}(k^4), & b>0,
\end{cases}
\end{aligned}
\end{equation}
with
\bea
D_4=\frac{\eta}{q^2}\kappa_{\rm EMD},~~
D_2(b)=\frac{\gamma_{\rm eff}(b)}{q^2}\kappa_{\rm EMD}.
\eea
Here all coefficients are computed from the EMD-axion Lifshitz holography. In particular, $\eta$ is the shear viscosity, $\kappa_{\rm EMD}$ is the  computed from the static momentum susceptibility, 
and $\gamma_{\rm eff}$ from the correlator $\langle\mathcal O_2\mathcal O_2\rangle$, 
(see \ref{si:emd-axion-shear-breaking}).  
The agreement between these coefficients and the quasinormal-mode dispersion relations provides a quantitative test of the NC effective description. 

\vspace{5pt} 
\textit{Discussion.} --  
We have shown that explicit translation breaking can convert shear subdiffusion into ordinary diffusion without opening a gap. 
In the boostless plasma, an unscreened dynamical gauge field generates a singular transverse susceptibility, $\chi_{PP}(0,k)\sim k^{-2}$.
Consequently, the velocity associated with a given momentum fluctuation vanishes as $k^2$, allowing finite drag to coexist with a diverging momentum lifetime. 
We establish this mechanism in an EFT formulated in NC geometry and in EMD--axion Lifshitz holography, and demonstrate the equivalence in their low-energy dynamics.

Our findings illustrate how internal degrees of freedom can fundamentally alter the hydrodynamic response to spacetime geometry. 
Lifshitz theories with identical spacetime symmetries
can exhibit either shear diffusion or
subdiffusion~\cite{Andrade:2022irg}, depending on the
infrared structure of their momentum susceptibility.
Conversely, relativistic and boostless plasmas can
share the same subdiffusive scaling despite their
different boost symmetries~\cite{Hernandez:2017mch,Ahn:2022azl}.
By treating momentum density and energy flux as
independent geometric responses, our NC formulation
reveals how the internal gauge field ties momentum
vorticity to magnetic flux, $ikP_y=qF_{xy}$.
This relation converts a regular magnetic flux
susceptibility into a singular momentum susceptibility.
As a result, the magnetic diffusion pole at finite
drag retains a nonvanishing residue in the momentum
correlator as $k\to0$, allowing a conserved magnetic
flux to govern the infrared dynamics of a nonconserved
momentum density.

More generally, suppose that a single transverse slow mode accounts for the leading singular part of the static momentum susceptibility, $\chi_{PP}(0,k)\sim k^{-a}$ with $a>0$. 
If this singularity survives translation breaking and the dissipative coefficients remain finite and nonzero, the leading relaxation rate changes from $k^{a+2}$ to $k^a$.
Translation breaking thus reduces the dynamical exponent of the transverse mode by two.
An intriguing question is whether the same mechanism governs momentum relaxation in systems where the singular susceptibility originates from other microscopic constraints, such as dipole conservation~\cite{Glodkowski:2022xje,Glorioso:2023chm}.

\vspace{0.7cm}
\subsection*{Acknowledgments}
We thank Hao-Tian Sun, Ya-Wen Sun and Zhi-Ling Wang for useful discussions. This work is supported by the National Natural Science Foundation of China grant No. 12375041 and 12575046. 
X.W. acknowledge the support of the start-up funding 2025F0201-000-02 and the CFP funding 2026A0201-405-09 by ShanghaiTech University. 
GPT-6.2 Sol and GPT-6.3 Astra (OpenAI) were used to assist with numerical computations, code development, and manuscript preparation. All scientific ideas, physical interpretations, and conclusions are those of the authors, who independently verified the reported results and take full responsibility for the manuscript.

\vspace{2cm}


\onecolumngrid
\clearpage
\renewcommand\thefigure{S\arabic{figure}}    
\setcounter{figure}{0} 
\renewcommand{\theequation}{S\arabic{equation}}
\setcounter{equation}{0}
\renewcommand{\thesection}{SI\arabic{section}}
\section*{Supplementary Information}
\setlength{\parskip}{0.75\baselineskip plus 1pt minus 1pt}

\section{Effective theory of hydrodynamics in Newton-Cartan geometry with a dynamical gauge field}
\label{app:eft}

In this appendix, we construct the effective field theory of the non-boost invariant fluids, with a dynamical $U(1)$ gauge field. We start from EFT defined in the Newton-Cartan geometry specified by the external geometric sources. We consider a $U(1)$ gauge field and then integrate out its dynamics by making it on-shell. After the construction of EFT, we discuss the physical properties. 

\subsection{Classifications of Vielbeins} 
We describe Newton--Cartan geometry by the frame fields $(\tau,e^i)$,
\begin{equation}
\tau=\tau_\mu dx^\mu,\qquad
e^i=e_\mu{}^i dx^\mu,
\end{equation}
with $x^\mu=(t,x,y)$ and $i=x,y$, without imposing boost symmetry.  
Here we focus on 2+1 spacetime dimensions, generalization to other dimensions is straightforward. Collect the coframe components into a matrix, with coordinate index $\mu$ labeling rows and frame index $A=0,x,y$ labeling columns:
\begin{equation}
M_\mu{}^A=(\tau_\mu,e_\mu{}^x,e_\mu{}^y),\qquad e\equiv\det M.
\end{equation}
Here $e$ is the spacetime volume density. 

The static homogeneous background is
\begin{equation}
\tau_b=dt,\qquad e_b^x=dx,\qquad e_b^y=dy.
\end{equation}
The subscript $b$ denotes background fields. The background plus perturbations can be written as
\begin{equation}
\begin{aligned}
\tau&=dt+s_\varepsilon\,dt+s_{E_x}\,dx+s_{E_y}\,dy,\\
e^x&=dx+s_{P_x}\,dt+s_{\pi_{xx}}\,dx+s_{\pi_{yx}}\,dy,\\
e^y&=dy+s_{P_y}\,dt+s_{\pi_{xy}}\,dx+s_{\pi_{yy}}\,dy.
\end{aligned}
\end{equation}
All $s_{\cdots}$ are first-order geometric perturbations. Here $\pi_{ji}$ is the flux of $i$-momentum along $j$. For $\mathbf k=k\hat x$, the geometric sources are listed in Table~\ref{tab:nc-geometric-sources}.

\begin{table}[h!]
\centering
\small
\begin{tabular}{cccc}
\hline\hline
Operator~ & ~Source~ & ~NC component~ & ~Channel \\
\hline
$\varepsilon$ & $s_\varepsilon$ & $\delta\tau_t$ & L \\[1.2pt]
$\mathcal E^x$ & $s_{E_x}$ & $\delta\tau_x$ & L \\
$\mathcal E^y$ & $s_{E_y}$ & $\delta\tau_y$ & T \\
$P_x$ & $s_{P_x}$ & $\delta e_t{}^x$ & L \\
$P_y$ & $s_{P_y}$ & $\delta e_t{}^y$ & T \\[1.2pt]
\hline
$\pi_{xx}$ & $s_{\pi_{xx}}$ & $\delta e_x{}^x$ & L \\
$\pi_{yy}$ & $s_{\pi_{yy}}$ & $\delta e_y{}^y$ & L \\
$\pi_{xy}$ & $s_{\pi_{xy}}$ & $\delta e_x{}^y$ & T \\
$\pi_{yx}$ & $s_{\pi_{yx}}$ & $\delta e_y{}^x$ & T \\[1.2pt]
\hline\hline
\end{tabular}
\caption{Geometric perturbations for $\mathbf k=k\hat x$. L and T denote longitudinal and transverse channels.}
\label{tab:nc-geometric-sources}
\end{table}

The dual frame consists of the vectors $(v^\mu,e_i{}^\mu)$ satisfying the normalization conditions
\begin{equation}
\begin{aligned}
\tau_\mu v^\mu=1,~~~~ e_\mu{}^i v^\mu=0,~~~~
\tau_\mu e_i{}^\mu=0,~~~~ e_\mu{}^j e_i{}^\mu=\delta_i{}^j.
\end{aligned}
\end{equation} 
We do not impose local Galilean (Milne) boost symmetry, in contrast to conventional Newton--Cartan geometry for 
Galilean-invariant systems. The resulting geometric structure is often referred to as Aristotelian geometry \cite{deBoer:2020xlc, deBoer:2017abi}. 
In particular, the frame time vector $v^\mu$ defines a preferred local time direction, which need not coincide with the thermal 
flow direction $U^\mu$ introduced below. 
The absence of boost symmetry also allows the momentum density and the particle current to be independent, leaving their relation to be determined by the effective theory rather than fixed by a boost Ward identity.

These vectors form the rows of the inverse coframe matrix,
\begin{equation}
\begin{aligned}
(M^{-1})_A{}^\mu&=(v^\mu,e_x{}^\mu,e_y{}^\mu),\qquad\qquad
(M^{-1})_A{}^\mu M_\mu{}^B=\delta_A{}^B,\qquad
M_\mu{}^A(M^{-1})_A{}^\nu=\delta_\mu{}^\nu.
\end{aligned}
\end{equation}

\subsection{Thermal vector and temperature of the fluid} 
We introduce the fluid velocity vector $U=U^\mu\partial_\mu$, normalized by the NC clock one-form
\begin{equation}
\tau_\mu U^\mu=1.
\end{equation}
For a local temperature $T>0$, we define the thermal vector by
\begin{equation}
\beta^\mu\equiv\frac{U^\mu}{T}.
\end{equation}
Its contraction with the clock gives the inverse temperature,
\begin{equation}
\beta\equiv\tau_\mu\beta^\mu=\frac{1}{T},\qquad T=\beta^{-1}.
\end{equation}

The source-response expansions below use a static reference thermal flow, while subsection~\ref{transverseElectricInertia} retains dynamical transverse velocity fluctuations $U^\mu=(1,0,u_y(t,x))$, meaning that $u_y$ evolves according to the fluid equations rather than being fixed to zero.

\noindent
\subsection{Internal gauge field and chemical potential of the fluid} 
We use Fraktur symbols $\mathfrak{a}_\mu$ to denote coordinate components of the gauge field, while $a_0,a_i$ denote frame components. Notice that, $a_0,a_i$ have independent variations compared with the geometric sources, while variations of $\mathfrak{a}_\mu$ are determined by both $a_0,a_i$ and geometric sources. The transverse construction in the main text can be generalized to arbitrary coframes and frame components $(a_0,a_i)$, in a fixed gauge, as
\begin{equation}
a=\mathfrak{a}_\mu dx^\mu=a_0\tau+a_i e^i,\qquad \mathfrak{a}_\mu=a_0\tau_\mu+a_i e_\mu{}^i.
\end{equation}
With the vielbeins unchanged, define the $U(1)$ gauge transformation of the frame components by
\begin{equation}
a_0\to a_0+v^\mu\partial_\mu\alpha,\qquad a_i\to a_i+e_i{}^\mu\partial_\mu\alpha,
\end{equation}
where $\alpha(x)$ is a local gauge parameter. The completeness relation $\tau_\mu v^\nu+e_\mu{}^i e_i{}^\nu=\delta_\mu{}^\nu$ then implies $\mathfrak{a}_\mu\to\mathfrak{a}_\mu+\partial_\mu\alpha$, or equivalently $a\to a+d\alpha$.

The gauge-invariant thermal chemical potential is
\begin{equation}
\mu_{\rm th}=T(\beta^\mu\mathfrak{a}_\mu+\Lambda_\beta).
\end{equation}
Here $\Lambda_\beta$ is the thermal $U(1)$ compensator. Under $\mathfrak{a}_\mu\to\mathfrak{a}_\mu+\partial_\mu\alpha$, it transforms as $\Lambda_\beta\to\Lambda_\beta-\beta^\mu\partial_\mu\alpha$. 
Physically, the chemical potential characterizes the thermodynamic cost of adding a unit of charge to the fluid. Since the thermal vector $\beta^\mu$ generates thermal evolution, 
the chemical potential is naturally associated with the gauge connection along the thermal direction rather than the frame time direction.

We choose $\Lambda_\beta=0$ locally, assuming compatible 
thermal boundary conditions. Then the residual gauge  transformations satisfy 
$\beta^\mu\partial_\mu\alpha=0$. In this gauge, we distinguish
\begin{equation}
\begin{aligned}
\mu_{\rm th}
&=U^\mu\mathfrak{a}_\mu
=a_0+a_i e_\mu{}^i U^\mu,\\
\mu_{\rm fr}
&\equiv v^\mu\mathfrak{a}_\mu=a_0.
\end{aligned}
\end{equation}
The local thermodynamic potential depends on $\mu_{\rm th}$ 
rather than $\mu_{\rm fr}$. With $v^i\equiv e_\mu{}^i U^\mu$, 
it can be written as
\begin{equation}
\label{thermopotential}
p(T,\mu_{\rm th})=p(T,a_0+a_i v^i).
\end{equation}
When the thermal flow is not aligned with the frame time 
direction, the spatial components of the gauge connection 
contribute to the thermal chemical potential through $a_i v^i$. 
This provides the geometric origin of the coupling between 
the internal gauge field and the momentum source under the 
frame-fixed variation adopted below. 
{\color{black} Here $dp = s dT +n_q d\mu_{\text{th}} $, which is different from \cite{deBoer:2020xlc} for the non-boost fluids, where the fluid velocity is an independent thermodynamic variable. In Eq.\eqref{thermopotential}, the thermal potential depends on the fluid velocity $v^i$ through the $\mu_{\text{th}}$ as shown in Eqns.\eqref{vary1} and \eqref{vary2}.}

\subsection{Variations with respect to vielbeins}
We vary the coframes $(\tau_\mu,e_\mu{}^i)$ {\em at fixed thermal vector $\beta^\mu$ and fixed internal frame components $(a_0,a_i)$}. Thus $T$, $U^\mu$, the inverse frame, and $\mathfrak{a}_\mu$ are affected by the geometric variations, while they are not independently held fixed.
\begin{itemize}
\setlength{\parsep}{0.75\baselineskip plus 1pt minus 1pt}
\setlength{\itemsep}{0.75\baselineskip plus 1pt minus 1pt}
\item \textbf{Volume density $e$.}
Using the coframe matrix and volume density defined above, the matrix variation identities give
\begin{equation}
\begin{aligned}
\delta e&=e\,\mathrm{Tr}(M^{-1}\delta M)
=e(v^\mu\delta\tau_\mu+e_i{}^\mu\delta e_\mu{}^i).
\end{aligned}
\end{equation}

\item \textbf{Temperature $T$.}
At fixed $\beta^\mu$, the scalar inverse temperature $\beta=\tau_\mu\beta^\mu$ varies only through the clock,
\begin{equation}
\delta\beta=\beta^\mu\delta\tau_\mu,\qquad
\delta T=-T^2\delta\beta=-TU^\mu\delta\tau_\mu.
\end{equation}
Consequently $\delta U^\mu=\beta^\mu\delta T$, i.e., fixing $\beta^\mu$ does not fix $T$ or $U^\mu$.

\item \textbf{Thermal and frame chemical potentials.} 
The local thermal potential $p(T,\mu_{\rm th})$ depends on the thermal chemical potential, while $\mu_{\rm fr}$ specifies frame temporal data, not a second independent thermodynamic chemical potential.
At fixed $\beta^\mu$, separating the temperature and connection contributions gives
\begin{equation}
\label{vary1}
\delta\mu_{\rm th}=\frac{\mu_{\rm th}}{T}\delta T+U^\mu\delta\mathfrak{a}_\mu.
\end{equation}
If the coordinate components were held fixed, only the first term would remain. Here the frame components are fixed instead, so
\begin{equation}
\label{vary2}
\delta\mathfrak{a}_\mu=a_0\delta\tau_\mu+a_i\delta e_\mu{}^i.
\end{equation}
Combining this with the temperature variation yields
\begin{equation}
\begin{aligned}
\delta\mu_{\rm th}&=a_iU^\mu\delta e_\mu{}^i
-(\mu_{\rm th}-\mu_{\rm fr})U^\mu\delta\tau_\mu,\qquad\qquad
\delta\mu_{\rm fr}=\delta a_0=0.
\end{aligned}
\end{equation}
Thus fixed frame chemical potential does not imply fixed thermal chemical potential. For the transverse example, $\tau=dt$ and $U^\mu=(1,0,0)$ give $\delta T=0$ and $\delta\mu_{\rm th}=a_y  s_{P_y}$, while $\delta\mu_{\rm fr}=0$.

\end{itemize}

\subsection{Variation of the thermal potential density}
Define the thermal potential density, by
\begin{equation}
\begin{aligned}
\mathcal L&\equiv e\,p(T,\mu_{\rm th}),\qquad
s\equiv\left(\frac{\partial p}{\partial T}\right)_{\mu_{\rm th}},\qquad
n_q\equiv\left(\frac{\partial p}{\partial\mu_{\rm th}}\right)_T,\qquad
\chi_{Tq}\equiv\frac{\partial^2p}{\partial T\,\partial\mu_{\rm th}}
=\left(\frac{\partial s}{\partial\mu_{\rm th}}\right)_T
=\left(\frac{\partial n_q}{\partial T}\right)_{\mu_{\rm th}}.
\end{aligned}
\end{equation}
We take $a_0=\bar\mu_{\rm th}+\varphi$, with $\varphi\equiv\delta a_0$ and $\bar a_i=0$. The thermodynamic quantities with a bar are evaluated at $(\bar T,\bar\mu_{\rm th})$. We vary only the vielbeins at fixed $\beta^\mu=(1/\bar T,0,0)$ and intrinsic fields $(a_0, a_x, a_y)=(\bar\mu_{\rm th},0,0)$, so their field variations vanish here. Retain terms linear in the vielbein perturbation $\delta M$ and at most second order in the total fluctuations $(\varphi,a_i,\delta M)$. Superscripts below count vielbein order only. Expanding the thermodynamic coefficients about the equilibrium background gives
\begin{equation}
\begin{aligned}
\delta p&=-\bar T\bar s\bar U^\mu\delta\tau_\mu
-\bar T\bar\chi_{Tq}\varphi\bar U^\mu\delta\tau_\mu
+\bar n_qa_i\bar U^\mu\delta e_\mu{}^i+\cdots,\\
\delta\mathcal L&=\bar e\Bigl[(\bar p\bar v^\mu-\bar T\bar s\bar U^\mu)\delta\tau_\mu
+\bar p\bar e_i{}^\mu\delta e_\mu{}^i+\varphi(\bar n_q\bar v^\mu-\bar T\bar\chi_{Tq}\bar U^\mu)\delta\tau_\mu
+\bar n_q(a_i\bar U^\mu+\varphi\bar e_i{}^\mu)\delta e_\mu{}^i\Bigr]+\cdots.
\end{aligned}
\end{equation}
Here $\delta p$ and $\delta\mathcal L$ denote variations compared with the unperturbed geometry, with the intrinsic fields fixed. The ellipses omit terms quadratic or higher in vielbeins and total cubic or higher terms. Since $\bar v^i=0$, $\mu_{\rm th}-a_0=a_iv^i$ produces no term linear in vielbeins when multiplied by $\delta\tau_\mu$. The scalar terms instead come from expanding the coefficients of $p\, \delta e$ and $e\,s\, \delta T$, while no independent variation of $\varphi$ is taken.

For $\bar U^\mu=\bar v^\mu=(1,0,0)$ and $\bar e=1$, the term linear in vielbeins becomes
\begin{equation}
\begin{aligned}
\mathcal L^{(1)}&=-(\bar T\bar s-\bar p)s_\varepsilon
+\bar p(s_{\pi_{xx}}+s_{\pi_{yy}})+\sum_{i=x,y}\bar n_qa_i s_{P_i}+(\bar n_q-\bar T\bar\chi_{Tq})\varphi s_\varepsilon
+\bar n_q\varphi(s_{\pi_{xx}}+s_{\pi_{yy}})+\cdots.
\end{aligned}
\end{equation}
The background thermodynamic energy density is defined by
\begin{equation}
\bar\varepsilon_{\rm th}\equiv\bar T\bar s+\bar\mu_{\rm th}\bar n_q-\bar p.
\end{equation}

The first two terms encode the background energy--momentum tensor. Both $a_i s_{P_i}$ and $\varphi s_\varepsilon,~\varphi s_{\pi_{ii}}$ are total second order and contribute to the quadratic action, although linear in vielbeins. Corrections proportional to $\varphi a_i s_{P_i}$ are total third order and are omitted. Source-free scalar potential terms are not part of this vielbein variation.

\subsection{Construction of the effective action of NC fluids}
We retain the temporal perturbation together with the spatial connection modes and denote the quadratic effective action by
\begin{equation}
\begin{aligned}
I^{(2)}&\equiv I^{(2)}[\varphi,a_i;\tau_\mu,e_\mu{}^i],\qquad i=x,y,
\end{aligned}
\end{equation}
where $a_0=\bar\mu_{\rm th}+\varphi,~~\varphi\equiv\delta a_0, ~~\bar a_i=0\,.$ 

Separate the quadratic action into the fluid-potential and source-coupling sector $I_{\rm ex}$ and the intrinsic curvature dynamics $I_{\rm in}$:
\begin{equation}
\begin{aligned}
I^{(2)}[\varphi,a_i;\tau_\mu,e_\mu{}^i]
&=I^{(2)}_{\rm ex}[\varphi,a_i;\tau_\mu,e_\mu{}^i]
+I^{(2)}_{\rm in}[\varphi,a_i;\tau_\mu,e_\mu{}^i]+I^{(2)}_{\text{diss}},\\
I^{(2)}_{\rm in}[\varphi,a_i;\tau_\mu,e_\mu{}^i]
&=\int dt\,d^2x
\left[\frac{\vartheta}{2}F_{ti}F_{ti}
-\frac{\kappa}{4}F_{ij}F_{ij}\right]=\int dt\,d^2x
\left[\frac{\vartheta}{2}(F_{tx}^2+F_{ty}^2)
-\frac{\kappa}{2}F_{xy}^2\right].
\end{aligned}
\end{equation}
Here $F_{\mu\nu}=\partial_\mu\mathfrak a_\nu-\partial_\nu\mathfrak a_\mu$ is evaluated to first order, and repeated spatial indices $i,j=x,y$ are summed. Thus $F_{ij}F_{ij}=2F_{xy}^2$. In non-relativistic systems, $\vartheta$ and $\kappa$ are independent coefficients. 
In principle, we can add mass terms $m^2 \varphi^2$ or $m^2 a_ia^i$ in the EFT action to break the $U(1)$ symmetry. If we construct dual field theories of the Einstein-Proca Lifshitz holography, mass terms should be considered.

Here $I_{\rm ex}^{(2)}$ describes the 2nd order contributions from the fluid thermodynamic potential and its coupling to the external geometric sources, whereas $I_{\rm in}^{(2)}$ describes the intrinsic dynamics of the internal gauge field. Both sectors depend on the intrinsic fields $(\varphi,a_i)$ and the geometry. 
The term $I_{\rm diss}^{(2)}$ accounts for dissipation
and is specified below through constitutive relations and Rayleigh functionals.

We first consider the perfect fluids and ignore the dissipative terms. The first variation of the quadratic action in intrinsic frame variables is
\begin{equation}
\label{variationIntrinsic}
\begin{aligned}
\delta I^{(2)}[\varphi,a_i;\tau_\mu,e_\mu{}^i]
&=\int dt\,d^2x\,e\,\Bigl[
-\mathcal E^\mu\delta\tau_\mu
+\mathcal T_i{}^\mu\delta e_\mu{}^i+(\tau_\mu J^\mu+\tau_\mu K^\mu)\delta a_0
+(e_\mu{}^iJ^\mu+e_\mu{}^iK^\mu)\delta a_i\Bigr].
\end{aligned}
\end{equation}
Throughout this appendix, the geometric responses $\mathcal E^\mu$ and $\mathcal T_i{}^\mu$ are defined by varying the coframes at fixed thermal vector $\beta^\mu$ and fixed intrinsic frame components $(a_0,a_i)$, including the induced variation of the coordinate connection. They satisfy $\mathcal E^\mu=\mathcal E_{\rm coord}^\mu-a_0(J^\mu+K^\mu)$ and $\mathcal T_i{}^\mu=\mathcal T_{i,\rm coord}{}^\mu+a_i(J^\mu+K^\mu)$, where the subscript $\rm coord$ denotes the corresponding geometric responses defined at fixed coordinate components $\mathfrak a_\mu$. The background is fixed, so $\delta a_0=\delta\varphi$. The fluid and intrinsic connection contributions are defined separately by
\begin{equation}
\begin{aligned}
J^\mu&\equiv\frac{1}{e}\left.\Bigl(v^\mu\frac{\delta I_{\rm ex}}{\delta a_0}
+e_i{}^\mu\frac{\delta I_{\rm ex}}{\delta a_i}\Bigr)\right|_{\tau,e}
=\frac{1}{e}\left.\frac{\delta I_{\rm ex}}{\delta\mathfrak a_\mu}\right|_{\tau,e},\qquad\qquad
K^\mu\equiv\frac{1}{e}\left.\Bigl(v^\mu\frac{\delta I_{\rm in}}{\delta a_0}
+e_i{}^\mu\frac{\delta I_{\rm in}}{\delta a_i}\Bigr)\right|_{\tau,e}
=\frac{1}{e}\left.\frac{\delta I_{\rm in}}{\delta\mathfrak a_\mu}\right|_{\tau,e}.
\end{aligned}
\end{equation}
Both sectors depend on $(\varphi,a_i)$. $J^\mu$ is the fluid-sector particle current, while $K^\mu$ is the intrinsic Euler--Lagrange contribution, not an additional particle current. On the source-free flat background, integration by parts gives
\begin{equation}
\begin{aligned}
F_{ti}&=\partial_t a_i-\partial_i\varphi, \qquad F_{ji}=\partial_j a_i-\partial_i a_j,\qquad
K^t=\vartheta\partial_iF_{ti},\quad~~~~~~
K^i=-\vartheta\partial_tF_{ti}+\kappa\partial_jF_{ji}.
\end{aligned}
\end{equation}
The connection is intrinsic and reconstructed as $\mathfrak a_\mu=(\bar\mu_{\rm th}+\varphi)\tau_\mu+a_i e_\mu{}^i$, rather than an independent external source.

{\color{black}
We finally make a comment for the finite density state. As explained in \cite{Hernandez:2017mch}, one can assume a fixed and non-dynamical background charge density $-\bar n_q$, analogous to immobile compensating ions, so that the homogeneous state of the dynamical $U(1)$ theory is overall neutral and satisfies the Gauss constraint.
This background cancels the equilibrium charge tadpole but does not fluctuate, based on which we consider the hydrodynamics of the finite density fluids. 
}

\subsection{Particle-number conservation from gauge invariance}
We keep $\Lambda_\beta=0$. At fixed coframes, the first variation with respect to the intrinsic fields is
\begin{equation}
\begin{aligned}
\delta I^{(2)}
&=\int dt\,d^2x\,e\,\Bigl[(\tau_\mu J^\mu+\tau_\mu K^\mu)\delta a_0+(e_\mu{}^iJ^\mu+e_\mu{}^iK^\mu)\delta a_i\Bigr].
\end{aligned}
\end{equation}
For particle-number continuity, impose stationarity along the phase direction $\delta a_0=v^\nu\partial_\nu\alpha$, $\delta a_i=e_i{}^\nu\partial_\nu\alpha$, with $\alpha$ a smooth and arbitrary function. Coframe completeness and integration by parts give
\begin{equation}
\begin{aligned}
0=\left.\delta I^{(2)}\right|_{\rm phase}
&=\int dt\,d^2x\,e(J^\mu+K^\mu)\partial_\mu\alpha=-\int dt\,d^2x\,\alpha\,\partial_\mu\bigl[e(J^\mu+K^\mu)\bigr].
\end{aligned}
\end{equation}
Thus the phase equation is $\partial_\mu[e(J^\mu+K^\mu)]=0$. Its stationarity is a dynamical condition, while not a residual gauge symmetry of the full action at $\Lambda_\beta=0$. The remaining intrinsic dynamics and dissipative constitutive relations must be specified separately.

The intrinsic sector depends only on $F=d a$ and is separately invariant under $a\to a+d\alpha$. Its Euler--Lagrange derivative therefore obeys the off-shell gauge identity 
\begin{equation}
\partial_\mu(eK^\mu)\equiv0.
\end{equation}
On the source-free flat background, this is verified directly,
\begin{equation}
\begin{aligned}
\partial_tK^t+\partial_iK^i
&=\vartheta\partial_t\partial_iF_{ti}
-\vartheta\partial_i\partial_tF_{ti}+\kappa\partial_i\partial_jF_{ji}=0,
\end{aligned}
\end{equation}
since partial derivatives commute and $F_{ji}=-F_{ij}$. Subtracting this identity from the phase equation gives particle-number conservation,
\begin{equation}
\frac{1}{e}\partial_\mu(eJ^\mu)=0.
\end{equation}
On the source-free flat rest background, with $\delta J^t=\delta n_q$, the linearized equation is
\begin{equation}
\partial_t\delta n_q+\partial_i\delta J^i=0.
\end{equation}
This derivation uses only the phase-direction equation and the gauge identity of $I_{\rm in}$.

\subsection{Rewriting the connection variation in vielbein variables}
We now restrict the frame-variable variation to geometric sources at fixed intrinsic fields. For $\mathfrak a_\mu=a_0\tau_\mu+a_i e_\mu{}^i$, the chain rule gives
\begin{equation}
\begin{aligned}
\delta\mathfrak a_\mu
&=a_0\delta\tau_\mu+a_i\delta e_\mu{}^i
+\tau_\mu\delta a_0+e_\mu{}^i\delta a_i.
\end{aligned}
\end{equation}
For the geometric-source variation, we hold $(a_0,a_i)$ fixed, so $\delta a_0=\delta a_i=0$. This also fixes $\varphi$, without setting it to zero. Restricting the full variation gives
\begin{equation}
\left.\delta I^{(2)}[\varphi,a_i;\tau_\mu,e_\mu{}^i]\right|_{a_0,a_i}
=\int dt\,d^2x\,e\,
\Bigl[-\mathcal E^\mu\delta\tau_\mu
+\mathcal T_i{}^\mu\delta e_\mu{}^i\Bigr].
\end{equation}
Here the geometric responses at fixed intrinsic frame components are
\begin{equation}
\begin{aligned}
\mathcal E^\mu
&=\mathcal E_{\rm coord}^\mu-a_0(J^\mu+K^\mu),\qquad\qquad
\mathcal T_i{}^\mu
=\mathcal T_{i,\rm coord}{}^\mu+a_i(J^\mu+K^\mu).
\end{aligned}
\end{equation}
The unsubscripted responses are the geometric-source-conjugate operators used below, while the subscript $\rm coord$ is reserved for the auxiliary responses defined at fixed coordinate connection. There is no independent external connection source in this description. Holding $(a_0,a_i)$ fixed in this source variation does not freeze their dynamics. 
Both $J^\mu$ and $K^\mu$ must be retained. 

On the flat rest background, the vielbein-source variation can be written in components as 
\begin{equation}
\label{couplingSR}
\begin{aligned}
\left.\delta I^{(2)}[\varphi,a_i;\tau_\mu,e_\mu{}^i]\right|_{a_0,a_i}
&=\int dt\,d^2x\,\Bigl[
-\underbrace{\varepsilon\,s_\varepsilon}_{\text{fixed-frame energy density}}
-\underbrace{\sum_{i=x,y}\mathcal E^{i}\,s_{E_i}}_{\text{energy flux}}+\underbrace{\sum_{i=x,y}P_i\,s_{P_i}}_{\text{momentum density}}
+\underbrace{\sum_{i,j=x,y}\pi_{ji}\,s_{\pi_{ji}}}_{\text{momentum flux}}\Bigr].
\end{aligned}
\end{equation}
Here $\varepsilon=\mathcal E^{t}$, $P_i=\mathcal T_i{}^{t}$, and $\pi_{ji}=\mathcal T_i{}^{j}$ where $\pi_{ji}$ transports $i$-momentum along $j$. 
The quantity $\varepsilon$ is the clock-source-conjugate energy response at fixed frame connection and should not be identified directly with the thermodynamic energy density $\varepsilon_{\rm th}$.
The coefficients are the first-order geometric responses selected by the quadratic action, where $s_{\cdots}$ denotes the first-order vielbein-source variation itself, without an additional $\delta$ in the component notation. 
In particular, the mixed term $\bar n_q a_i s_{P_i}$ contributes $\bar n_q a_i$ to $P_i$.

\subsection{Energy and momentum conservation from Stueckelberg fields}
Introduce coordinate-displacement fields $\pi^\mu=(\pi^t,\pi^i)$ through $X^\mu(x)=x^\mu+\pi^\mu(x)$. The coframes and intrinsic frame components are completed by
\begin{equation}
\begin{aligned}
\widetilde\tau_\mu(x)&=\partial_\mu X^\nu\,\tau_\nu(X(x)),\\
\widetilde e_\mu{}^i(x)&=\partial_\mu X^\nu\,e_\nu{}^i(X(x)),\\
\widetilde a_0(x)&=a_0(X(x)),\\
\widetilde a_i(x)&=a_i(X(x)).
\end{aligned}
\end{equation}
On the homogeneous flat background, the linearized transformations $\delta_\xi\tau_\mu=\partial_\mu\xi^t$, $\delta_\xi e_\mu{}^i=\partial_\mu\xi^i$, and $\delta_\xi\pi^\mu=-\xi^\mu$ leave the source combinations below invariant. The intrinsic-field displacement variations at $X=x$ are listed alongside them:
\begin{equation}
\begin{aligned}
\widetilde s_\varepsilon&=s_\varepsilon+\partial_t\pi^t,
&\widetilde s_{E_i}&=s_{E_i}+\partial_i\pi^t,\\
\widetilde s_{P_i}&=s_{P_i}+\partial_t\pi^i,
&\widetilde s_{\pi_{ji}}&=s_{\pi_{ji}}+\partial_j\pi^i,\\
\delta_\pi\widetilde a_0&=(\partial_\nu a_0)\delta\pi^\nu,
&\delta_\pi\widetilde a_i&=(\partial_\nu a_i)\delta\pi^\nu.
\end{aligned}
\end{equation}
The intrinsic components are pulled back as scalars, so $\widetilde{\mathfrak a}_\mu=\widetilde a_0\widetilde\tau_\mu+\widetilde a_i\widetilde e_\mu{}^i$ is the full connection pullback. Keep the uncompleted intrinsic fields and the reference thermal vector fixed. Apply this completion before retaining total second order, including the background linear terms, and denote the result by $I_{\rm St}^{(2)}$.

Starting from the intrinsic-variable variation in (\ref{variationIntrinsic}), the linearized displacement variation is
\begin{equation}
\begin{aligned}
\delta_\pi I_{\rm St}^{(2)}
&=\int dt\,d^2x\,\Bigl[
-\delta\mathcal E^\mu\partial_\mu\delta\pi^t
+\delta\mathcal T_i{}^\mu\partial_\mu\delta\pi^i+\bar n_q\partial_\nu\varphi\,\delta\pi^\nu\Bigr]\\
&=\int dt\,d^2x\,\Bigl[
(\partial_\mu\delta\mathcal E^\mu
+\bar n_q\partial_t\varphi)\delta\pi^t+(-\partial_\mu\delta\mathcal T_i{}^\mu
+\bar n_q\partial_i\varphi)\delta\pi^i\Bigr].
\end{aligned}
\end{equation}
Here $\delta\mathcal E^\mu$ and $\delta\mathcal T_i{}^\mu$ are the first-order responses with equilibrium backgrounds subtracted. After dropping boundary terms, stationarity under arbitrary $\delta\pi^t$ and $\delta\pi^i$ gives the fixed-frame energy and momentum balance equations
\begin{equation}
\label{balanceEnergyMomentum}
\begin{aligned}
\partial_t\delta\varepsilon
+\partial_j\delta\mathcal E^{j}
&=-\bar n_q\partial_t\varphi,\\
\partial_t\delta P_i
+\partial_j\delta\pi_{ji}
&=\bar n_q\partial_i\varphi,\qquad i=x,y.
\end{aligned}
\end{equation}
The displayed terms arise from the intrinsic scalar pullback, not dissipation. These balance equations do not replace the intrinsic-field dynamics or their dissipative constitutive closure.

\subsection{Thermal continuity equation}
On the source-free flat rest background, write $a_0=\bar\mu_{\rm th}+\varphi$, with $\bar\mu_{\rm th}$ and $\bar T$ constant, and retain $\varphi$. All responses below are first-order fluctuations with equilibrium backgrounds subtracted. At this order $\delta\mu_{\rm th}=\varphi$ and $\delta p=\bar s\,\delta T+\bar n_q\varphi$. For local-equilibrium fluctuations, $\varepsilon_{\rm th}=Ts+\mu_{\rm th}n_q-p$ and the fixed-frame clock coupling give
\begin{equation*}
\begin{aligned}
\delta\varepsilon+\bar\mu_{\rm th}K^t
&=\delta(Ts-p)=\bar T\,\delta s-\bar n_q\varphi,\\
\delta\varepsilon_{\rm th}-\bar\mu_{\rm th}\delta n_q
&=\bar T\,\delta s.
\end{aligned}
\end{equation*}
The coordinate-fixed stress of the intrinsic curvature sector starts at second order because $\bar F_{\mu\nu}=0$, while its fixed-frame contribution $-\bar\mu_{\rm th}K^t$ is first order. The first-order term $\bar n_q\varphi$, arising from the chemical-potential perturbation multiplying the equilibrium density, must therefore be included when defining the thermodynamic heat current:
\begin{equation}
\label{heatCurrentDefinition}
\begin{aligned}
\mathcal Q^\mu&\equiv\delta\mathcal E^\mu+\bar\mu_{\rm th}K^\mu
+\bar n_q\varphi\bar v^\mu,\qquad \bar v^\mu=(1,0,0),\\
\mathcal Q^t&=\delta\varepsilon_{\rm th}-\bar\mu_{\rm th}\delta n_q=\bar T\,\delta s.
\end{aligned}
\end{equation}
Using the fixed-frame energy balance in (\ref{balanceEnergyMomentum}) and the intrinsic identity $\partial_\mu K^\mu\equiv0$ gives
\begin{equation}
\begin{aligned}
\partial_\mu\mathcal Q^\mu
&=\partial_\mu\delta\mathcal E^\mu
+\bar\mu_{\rm th}\partial_\mu K^\mu
+\bar n_q\partial_t\varphi=-\bar n_q\partial_t\varphi+0+\bar n_q\partial_t\varphi=0.
\end{aligned}
\end{equation}
With the local-equilibrium flux identification $\mathcal Q^i=\bar T\,\delta S^i$, the linearized thermal and entropy continuity equations are
\begin{equation}
\begin{aligned}
\bar T\,\partial_t\delta s+\partial_i\mathcal Q^i
&=0,~~~~~~~~
\partial_t\delta s+\partial_i\delta S^i
=0.
\end{aligned}
\end{equation}
The intrinsic scalar-pullback term in the fixed-frame energy balance cancels the corresponding term in the thermodynamic heat-current definition, yielding source-free thermal continuity at linear order.

\subsection{Longitudinal channel: thermal diffusion and current decay}
\label{app:thermaldiffusion}
We start from the quadratic fluctuation action $I^{(2)}=I_{\rm ex}+I_{\rm in}$, where $I_{\rm ex}$ contains the fluid potential and source couplings, and
\begin{equation}
I_{\rm in}=\int dt\,d^2x\,\left[\frac{\vartheta}{2}F_{ti}F_{ti}-\frac{\kappa}{4}F_{ij}F_{ij}\right].
\end{equation}
We keep $\Lambda_\beta=0$, write $a_0=\bar\mu_{\rm th}+\varphi$, and retain both $\varphi$ and $a_i$ as intrinsic fields. The equilibrium background is held fixed.  The equations below describe fluctuations, with $\delta J^t=\delta n_q$. 
From now on, we impose Eoms of $\varphi$ and $a_i$ in order to put the intrinsic fields on shell.

At fixed coframes on the flat rest background, $F_{ti}=\partial_ta_i-\partial_i\varphi$ and $F_{ij}=\partial_i a_j-\partial_j a_i$. The two sectors vary as
\begin{equation}
\begin{aligned}
\delta I_{\rm ex}\big|_{\tau,e}
&=\int dt\,d^2x\,\left[\delta n_q\,\delta\varphi+\delta J^i\,\delta a_i\right],\\
\delta I_{\rm in}\big|_{\tau,e}
&=\int dt\,d^2x\,\Bigl[
\vartheta F_{ti}(\partial_t\delta a_i-\partial_i\delta\varphi)-\frac{\kappa}{2}F_{ij}(\partial_i\delta a_j-\partial_j\delta a_i)\Bigr].
\end{aligned}
\end{equation}
For variations with vanishing boundary terms, integration by parts gives
\begin{equation}
\begin{aligned}
\left.\delta I^{(2)}\right|_{\tau,e}
=\int dt\,d^2x\,\Bigl[
&(\delta n_q+\vartheta\partial_iF_{ti})\delta\varphi+(\delta J^i-\vartheta\partial_tF_{ti}
+\kappa\partial_jF_{ji})\delta a_i\Bigr].
\end{aligned}
\end{equation}
Independent stationarity therefore yields the intrinsic fluctuation equations
\begin{equation}
\begin{aligned}
\delta n_q+\vartheta\partial_iF_{ti}&=0,\qquad\qquad
\delta J^i-\vartheta\partial_tF_{ti}
+\kappa\partial_jF_{ji}=0.
\end{aligned}
\end{equation}
For a purely longitudinal fluctuation along $x$, take $\partial_y=0$ and $a_y=0$, so $F_{xy}=0$. The $\varphi$ and $a_x$ equations reduce to
\begin{equation}
\label{longitudinalIntrinsicEOM}
\begin{aligned}
\delta n_q+\vartheta\partial_xF_{tx}&=0,\qquad\qquad
\delta J^x-\vartheta\partial_tF_{tx}=0.
\end{aligned}
\end{equation}

Let $(\varphi^\star,a_i^\star)$ denote a solution of the intrinsic equations for given coframes, with the gauge convention and boundary/initial data fixed. Substituting this solution back leaves the action formally as a functional of the vielbeins. We retain the same notation $I^{(2)}$
\begin{equation}
I^{(2)}[\tau,e]\equiv
I^{(2)}\big{[}\varphi^\star[\tau,e],a_i^\star[\tau,e];\tau,e\big{]}.
\end{equation}
The intrinsic fields are now induced responses to the vielbeins rather than independent sources. 
In particular, $\varphi^\star$ need not vanish. 
The chain-rule terms proportional to $\delta\varphi^\star$ and $\delta a_i^\star$ vanish by their equations of motion, so the geometric responses remain those defined in (\ref{couplingSR}), now evaluated on shell. Focusing on thermal diffusion and current decay along $x$, we take the energy part of (\ref{couplingSR}) and subtract the equilibrium responses,
\begin{equation}
\delta I^{(2)}\big|_{\rm energy}
=-\int dt\,d^2x\,\left[
\delta\varepsilon\,s_\varepsilon
+\delta\mathcal E^{x}\,s_{E_x}\right].
\end{equation}
Here $s_\varepsilon$ and $s_{E_x}$ are the infinitesimal clock-source variations, with exactly the same energy density and energy flux as in (\ref{couplingSR}).

All intrinsic quantities below are evaluated on shell and we suppress the stars. Taking $\mathcal Q^\mu=(h,q^x,0)$ in the heat-current definition (\ref{heatCurrentDefinition}) gives
\begin{equation}
\label{thermalEnergyDecomposition}
\begin{aligned}
\delta\varepsilon
&=h-\bar n_q\varphi-\bar\mu_{\rm th}K^t,\qquad\qquad
\delta\mathcal E^{x}
=q^x-\bar\mu_{\rm th}K^x.
\end{aligned}
\end{equation}
The induced chemical-potential and curvature terms are thus separated from the heat density and heat flux, not discarded. In the longitudinal channel, (\ref{longitudinalIntrinsicEOM}) implies
\begin{equation}
\label{longitudinalCurvatureConstraint}
\begin{aligned}
K^t=\vartheta\partial_xF_{tx}=-\delta n_q,&\qquad\qquad
K^x=-\vartheta\partial_tF_{tx}=-\delta J^x,
\end{aligned}
\end{equation}
and 
\bea
\partial_tK^t+\partial_xK^x=0.
\eea
Substituting (\ref{thermalEnergyDecomposition}) into the energy balance (\ref{balanceEnergyMomentum}), the term $-\bar n_q\partial_t\varphi$ cancels on both sides and the curvature divergence vanishes by (\ref{longitudinalCurvatureConstraint}). The remaining equation is simply
\begin{equation}
\label{longitudinalHeatContinuity}
\partial_t h+\partial_xq^x=0.
\end{equation}

To describe thermal diffusion and heat-current decay, we now adopt a minimal effective response relation in terms of the temperature perturbation and a relaxing heat flux,
\begin{equation}
\label{thermalRelaxationConstitutive}
h=c_V\,\delta T,\qquad
q^x=-\kappa_T\partial_x\delta T.
\end{equation}
Here $c_V>0$ is the effective heat capacity and $\kappa_T\geq0$ is the thermal conductivity.

To retain the decay of the energy current, we supplement the thermal response with a minimal dissipative constitutive relation for the intrinsic current, i.e.
\begin{equation}
\label{longitudinalCurrentDamping}
\delta J^x=-\sigma F_{tx},\qquad \sigma>0.
\end{equation}
The sign specifies damping in our convention for $F_{tx}$. This relation is an additional physical effect, in order that $\delta J^x$ includes the dissipative response.
It is not derived from the conservative action. We take $\vartheta>0$, $c_V>0$, and all response coefficients as local constants in this minimal channel.

Substituting $h$, $q^x$, and $\delta J^x$ from (\ref{thermalRelaxationConstitutive}) and (\ref{longitudinalCurrentDamping}), together with (\ref{longitudinalCurvatureConstraint}), into the energy constitutive relations (\ref{thermalEnergyDecomposition}) yields
\begin{equation}
\label{longitudinalEnergyConstitutive}
\begin{aligned}
\delta\varepsilon
&=c_V\delta T-\bar n_q\varphi
-\bar\mu_{\rm th}\vartheta\partial_xF_{tx},\qquad\qquad
\delta\mathcal E^{x}
=-\kappa_T\partial_x\delta T
-\bar\mu_{\rm th}\sigma F_{tx}.
\end{aligned}
\end{equation}
Thus the energy flux contains both Fourier conduction and the intrinsic-current contribution already fixed by the source response.

The first equation in (\ref{balanceEnergyMomentum}), restricted to the longitudinal channel, reads
\begin{equation}
\partial_t\delta\varepsilon
+\partial_x\delta\mathcal E^{x}
=-\bar n_q\partial_t\varphi.
\end{equation}
Inserting (\ref{longitudinalEnergyConstitutive}) cancels the chemical-potential term on both sides and gives
\begin{equation}
\label{longitudinalThermalFieldBalance}
\begin{aligned}
c_V\partial_t\delta T-\kappa_T\partial_x^2\delta T
&-\bar\mu_{\rm th}\vartheta\partial_x
\left[(\partial_t+\Gamma)F_{tx}\right]=0,
\end{aligned}
\end{equation}
where $\Gamma\equiv\sigma/\vartheta$.
Meanwhile, the second relation in (\ref{longitudinalCurvatureConstraint}) and (\ref{longitudinalCurrentDamping}) imply $\vartheta\partial_tF_{tx}=-\sigma F_{tx}$. Hence the coupled energy-balance and intrinsic-field problem reduces to
\begin{equation}
\label{thermalDiffusionEnergyRelaxation}
\begin{aligned}
(\partial_t-D_T\partial_x^2)\delta T&=0,\qquad\qquad
(\partial_t+\Gamma)F_{tx}=0,
\end{aligned}
\end{equation}
with $D_T\equiv\frac{\kappa_T}{c_V}$. 
On solutions of (\ref{thermalDiffusionEnergyRelaxation}), the flux in (\ref{longitudinalEnergyConstitutive}) therefore obeys the single factorized equation
\begin{equation}
\label{longitudinalEnergyCurrentEvolution}
(\partial_t+\Gamma)(\partial_t-D_T\partial_x^2)
\delta\mathcal E^{x}=0.
\end{equation}
For fluctuations proportional to $e^{-i\omega t+ikx}$, the coupled equations (\ref{thermalDiffusionEnergyRelaxation}) give
\begin{equation}
\label{thermalDiffusionEnergyCurrentDecay}
\begin{aligned}
(-i\omega+\Gamma)(-i\omega+D_Tk^2)&=0,\\
\omega_{\rm diff}=-iD_Tk^2,\qquad
\omega_{\rm decay}&=-i\Gamma.
\end{aligned}
\end{equation}
Finite corrections in $k$ to the decay rate require additional gradient response terms. 

\subsection{Transverse: electric inertia and the leading shear soft mode}
\label{transverseElectricInertia}
For dynamical transverse fluctuations, allow $U^\mu=(1,0,u_y)$ around the static reference state, where $u_y$ is the transverse coordinate velocity entering the fluid current and shear stress. We take $\mathbf k=k\hat x$, $k\neq0$, retain $a_y(t,x)$ and fix $a_0=\bar\mu_{\rm th}$, so $F_{ty}=\partial_ta_y$ and $F_{xy}=\partial_xa_y$. The thermal chemical potential then becomes $\mu_{\rm th}=U^\mu\mathfrak a_\mu=a_0+(s_{P_y}+u_y)a_y$. At fixed reference temperature, expanding $e\,p(T,\mu_{\rm th})$ to quadratic order therefore adds $\bar n_q u_y a_y$ to the static source coupling $\bar n_q s_{P_y}a_y$. Together with the electric and magnetic terms, the contributions relevant to variation with respect to $a_y$ are
\begin{equation}
\label{transverseElectricInertiaAction}
I_T^{(2)}\supset\int dt\,d^2x\,\left[
\frac{\vartheta}{2}F_{ty}^2-\frac{\kappa}{2}F_{xy}^2
 +\bar n_q(u_y+s_{P_y})a_y\right],
\quad\vartheta\geq0.
\end{equation}
Varying $a_y$ at fixed fluid variables and geometric sources, and integrating by parts, gives
\begin{equation}
\label{transverseElectricInertiaVariation}
\delta_{a_y}I_T^{(2)}=\int dt\,d^2x\,\left[
 -\vartheta\partial_tF_{ty}+\kappa\partial_xF_{xy}
 +\bar n_q(u_y+s_{P_y})\right]\delta a_y.
\end{equation}
Stationarity hence yields
\begin{equation}
\label{transverseElectricInertiaConnection}
\vartheta\partial_tF_{ty}-\kappa\partial_xF_{xy}
=\bar n_q(u_y+s_{P_y}).
\end{equation}
Varying the geometric momentum source $s_{P_y}$ at fixed intrinsic fields and fluid variables defines the linear momentum fluctuation,
\begin{equation}
\label{transverseElectricInertiaMomentum}
P_y(t,\mathbf x)\equiv
\left.\frac{\delta I_T^{(2)}}{\delta s_{P_y}(t,\mathbf x)}\right|_{a_0,a_i,U^\mu}
=\bar n_q a_y(t,\mathbf x).
\end{equation} In the $\omega=0$ limit, transverse momentum balance with $\pi_{xy}=-\eta\partial_xu_y$ gives $u_y=0$ for $k\neq0$ and $\eta>0$. The connection equation then reduces to $\kappa k^2a_y=\bar n_qs_{P_y}$, yielding
\begin{equation}
\label{transverseElectricInertiaSusceptibility}
\chi^{\rm soft}_{P_yP_y}(0,k)
=\frac{\delta P_y(k)}{\delta s_{P_y}(k)}
=\frac{\mathcal X}{k^2},\qquad\mathcal X\equiv\frac{\bar n_q^2}{\kappa},\quad\kappa>0.
\end{equation}
Thus electric inertia does not modify the static soft susceptibility. The corresponding static gradient functional is
\begin{equation}
\label{transverseStaticFunctional}
\mathcal F_T^{(2)}=\int d^2x\,\left[
\frac{(\partial_xP_y)^2}{2\mathcal X}-s_{P_y}P_y\right].
\end{equation}
With the preparation source removed, write $\mathcal F_{T,0}^{(2)}=\mathcal F_T^{(2)}[s_{P_y}=0]$. The momentum-conjugate velocity is
\begin{equation}
\label{transverseConjugateVelocity}
\frac{\delta\mathcal F_{T,0}^{(2)}}{\delta P_y}
=-\frac{1}{\mathcal X}\partial_x^2P_y.
\end{equation}
The connection equation becomes
\begin{equation}
\label{transverseElectricInertiaClosure}
u_y=\frac{\delta\mathcal F_{T,0}^{(2)}}{\delta P_y}+\frac{\vartheta}{\bar n_q^2}\partial_t^2P_y.
\end{equation}

For shear viscosity $\eta\geq0$, the $y$-momentum flux along $x$ is
\begin{equation}
\label{transverseElectricInertiaFlux}
\pi_{xy}=-\eta\partial_xu_y
=\frac{\eta}{\mathcal X}\partial_x^3P_y
 -\frac{\eta\vartheta}{\bar n_q^2}\partial_x\partial_t^2P_y.
\end{equation}
No pressure perturbation enters this off-diagonal component. The $i=y$ momentum balance in (\ref{balanceEnergyMomentum}) has no scalar force because $\partial_y\varphi=0$, and hence
\begin{equation}
\label{transverseElectricInertiaContinuity}
\partial_t\delta P_y+\partial_x\delta\pi_{xy}=0.
\end{equation}
Substituting (\ref{transverseElectricInertiaFlux}) yields
\begin{equation}
\label{transverseElectricInertiaEvolution}
\left(\partial_t+D_4\partial_x^4
 -\frac{\eta\vartheta}{\bar n_q^2}\partial_x^2\partial_t^2\right)\delta P_y=0,
\qquad D_4\equiv\frac{\eta}{\mathcal X}=\frac{\eta\kappa}{\bar n_q^2}.
\end{equation}
For fluctuations proportional to $e^{-i\omega t+ikx}$, the shear pole satisfies
\begin{equation}
\label{transverseElectricInertiaPole}
-i\omega+D_4k^4
 -\frac{\eta\vartheta}{\bar n_q^2}k^2\omega^2=0.
\end{equation}
On the slow branch $\omega=\mathcal{O}(k^4)$, the electric inertia term is $k^2\omega^2=\mathcal{O}(k^{10})$ and therefore does not change the leading shear momentum subdiffusion,
\begin{equation}
\label{transverseShearSubdiffusion}
\omega_{\rm shear}(k)=-iD_4k^4+\cdots.
\end{equation}

\subsection{Breaking the translation symmetry via linear axions} 
We introduce a minimal dissipation in the NC theory, where linear axion sources generate a drag force linear in velocity, while the leading transverse momentum susceptibility remains unchanged.

\noindent
{\em Linear sources and velocity drag.}
Couple two fixed neutral scalar sources to their operators,
\begin{equation}\label{si:nc-axion-source}
\Delta I_{\rm ax}=\int dt\,d^2x\,e\,\psi^I\mathcal O_I,
\qquad \bar\psi^1=bx,\quad \bar\psi^2=by.
\end{equation}
Here $\mathcal O_I$ are the scalar operators sourced by $\psi^I$, whose microscopic identification and low-energy response require matching to the underlying theory.
Under the displacement map $X^\mu=x^\mu+\pi^\mu$, $\delta_\pi\psi^I=\partial_i\bar\psi^I\delta\pi^i$. Its contribution to the variation is $\int e\,\delta\mathcal O_I\partial_i\bar\psi^I\delta\pi^i$. Combining this with the geometric variation and integrating by parts gives
\begin{equation}\label{si:nc-axion-ward}
\partial_t\delta P_i+\partial_j\delta\pi_{ji}
=\bar n_q\partial_i\varphi+f_i,\qquad
f_i=\delta\mathcal O_I\partial_i\bar\psi^I.
\end{equation}
The source coupling alone does not specify friction. In the flat frame at rest with the sources, let $u^i$ denote the fluid velocity relative to that frame. At quadratic order in the velocity, write the instantaneous dissipative functional as
\begin{equation}\label{si:nc-axion-rayleigh}
I^{(2)}_{\rm diss}=\frac{\lambda_\psi}{2}\int d^2x\,
\sum_I(u^j\partial_j\bar\psi^I)^2
=\frac{\gamma}{2}\int d^2x\,u_i u^i,
\qquad \gamma=\lambda_\psi b^2,\quad \lambda_\psi\geq0.
\end{equation}
Its velocity derivative defines the nonconservative force. Equivalently, the same force follows from the low-frequency axion response:
\begin{equation}\label{si:nc-axion-operator-response}
\delta\mathcal O_I^{\rm diss}=-\lambda_\psi u^j\partial_j\bar\psi^I,
\qquad f_i=-\frac{\delta I^{(2)}_{\rm diss}}{\delta u^i}=-\gamma u_i.
\end{equation}
Thus the velocity-squared Rayleigh prescription is the isotropic linear-axion specialization. Here $I^{(2)}_{\rm diss}$ is used as the Rayleigh dissipative functional, not as a velocity-squared term in the real conservative action.

\noindent
{\em Transverse slow mode.}
For $\partial_y=0$, the scalar force $\bar n_q\partial_y\varphi$ vanishes. Retain the static functional of Eq.~\eqref{transverseStaticFunctional}, with $\delta P_y=\bar n_q a_y$, $\mathcal X=\bar n_q^2/\kappa$ and $F_{ty}=\partial_ta_y$. All equilibrium coefficients are evaluated at fixed $b$, and $\bar n_q\neq0$. We take the Rayleigh functional,
\begin{equation}\label{si:nc-axion-shear-rayleigh}
I_{{\rm diss},T}^{(2)}[u_y,F_{ty}]=\frac12\int d^2x\left[
\eta(\partial_xu_y)^2+\gamma u_y^2+\sigma F_{ty}^2\right],
\qquad\eta,\gamma,\sigma\geq0.
\end{equation}
Here $\gamma=\lambda_\psi b^2$ is the bare axion drag. The drag force and shear stress are therefore
\begin{equation}
\label{si:nc-axion-rayleigh-force-stress}
\begin{aligned}
f_y&=-\frac{\partial(\gamma u_y^2/2)}{\partial u_y}=-\gamma u_y,\\
\delta\pi_{xy}&=-\frac{\partial[\eta(\partial_xu_y)^2/2]}{\partial(\partial_xu_y)}
=-\eta\partial_xu_y.
\end{aligned}
\end{equation}
With vanishing spatial boundary terms, the full velocity variation gives
\begin{equation}
\label{si:nc-axion-rayleigh-velocity-variation}
\begin{aligned}
-\frac{\delta I_{{\rm diss},T}^{(2)}}{\delta u_y}
&=f_y-\partial_x\delta\pi_{xy}=-\gamma u_y+\eta\partial_x^2u_y.
\end{aligned}
\end{equation}

The variation with respect to $\partial_ta_y=F_{ty}$ gives
\begin{equation}
\label{si:nc-axion-rayleigh-connection-variation}
-\frac{\delta I_{{\rm diss},T}^{(2)}}{\delta(\partial_ta_y)}
=-\sigma F_{ty}.
\end{equation}
At fixed fluid variables and geometric sources, the Lagrange--Rayleigh equation for $a_y$ is
\begin{equation}
\label{si:nc-axion-connection-rayleigh-principle}
\left.\frac{\delta I_{T,\rm cons}^{(2)}}{\delta a_y}\right|_{U^\mu,\tau_\mu,e_\mu{}^i}
-\frac{\delta I_{{\rm diss},T}^{(2)}}{\delta(\partial_ta_y)}=0,
\end{equation}
where $I_{T,\rm cons}^{(2)}$ is the conservative transverse action in Eq.~\eqref{transverseElectricInertiaAction}. This gives the connection equation
\begin{equation}\label{si:nc-axion-sigma-connection}
\vartheta\partial_tF_{ty}-\kappa\partial_xF_{xy}
=\bar n_q(u_y+s_{P_y})-\sigma F_{ty}.
\end{equation}
Since $F_{ty}=\partial_ta_y$, the electric inertia term is $O(\omega^2)$, one order higher in frequency than the Ohmic term $O(\omega)$. For fixed $\sigma>0$, their ratio is $O(\vartheta\omega/\sigma)$. We therefore neglect electric inertia in the first-order low-frequency response. Equation~\eqref{si:nc-axion-sigma-connection} then gives the momentum-conjugate variable and the velocity closure,
\begin{equation}\label{si:nc-axion-slow-closure}
\begin{aligned}
u_y-\frac{\sigma}{\bar n_q^2}\partial_t\delta P_y
&\simeq\frac{\delta\mathcal F_T}{\delta(\delta P_y)}=-\frac{\partial_x^2\delta P_y}{\mathcal X}-s_{P_y}.
\end{aligned}
\end{equation}
The momentum Ward identity remains
\begin{equation}\label{si:nc-axion-slow-momentum}
\partial_t\delta P_y=-(\gamma-\eta\partial_x^2)u_y.
\end{equation}

Combining the low-frequency velocity closure with the momentum balance, we define the effective mobility
\begin{equation}\label{si:nc-axion-sigma-effective-mobility}
\begin{aligned}
\tilde{\gamma}(k)&=\gamma+\eta k^2,\qquad
\tilde{\gamma}_{\rm eff}(k)=\frac{\tilde{\gamma}(k)}{1+\sigma \tilde{\gamma}(k)/\bar n_q^2},\\
\gamma_{\rm eff}&=\tilde{\gamma}_{\rm eff}(0)
=\frac{\gamma}{1+\sigma\gamma/\bar n_q^2}.
\end{aligned}
\end{equation}
For $\gamma>0$, $\gamma_{\rm eff}^{-1}=\gamma^{-1}+\sigma/\bar n_q^2$. The effective coefficient governs the reduced momentum relaxation, while it does not replace $\gamma$ in the microscopic force $f_y=-\gamma u_y$. At finite $k$ the whole mobility $\tilde{\gamma}(k)$, not only its drag part, is renormalized by $\sigma$.

In the first-order low-frequency approximation above, eliminating $u_y$ gives
\begin{equation}\label{si:nc-axion-sigma-evolution}
\partial_t\delta P_y(k)
=-\tilde{\gamma}_{\rm eff}(k)\left[
\frac{k^2}{\mathcal X}\delta P_y(k)-s_{P_y}(k)\right].
\end{equation}
Equivalently, the evolution equation for the transverse connection is
\begin{equation}
\label{si:nc-axion-a-evolution}
\partial_ta_y(k)=-\frac{\tilde{\gamma}_{\rm eff}(k)k^2}{\mathcal X}a_y(k)
+\frac{\tilde{\gamma}_{\rm eff}(k)}{\bar n_q}s_{P_y}(k).
\end{equation} Thus drag and Ohmic current enter through one effective mobility. For $e^{-i\omega t+ikx}$,
\begin{equation}\label{si:nc-axion-sigma-response}
\chi^R_{P_yP_y}(\omega,k)\simeq
\frac{\tilde{\gamma}_{\rm eff}(k)}{
 -i\omega+\tilde{\gamma}_{\rm eff}(k)k^2/\mathcal X}.
\end{equation}
Its static limit at fixed $k\neq0$ and $\tilde{\gamma}(k)>0$ is $\chi_{P_yP_y}(0,k)=\mathcal X/k^2$ where the effective mobility cancels. The soft pole has the leading behavior
\begin{equation}\label{si:nc-axion-shear-pole}
\omega_\perp=
\begin{cases}
-iD_4k^4+\mathcal O(k^6),&\gamma=0,\\
-iD_2k^2+\mathcal O(k^4),&\gamma>0,
\end{cases}
\end{equation}
where
\begin{equation}\label{si:nc-axion-sigma-diffusivities}
D_4=\frac{\eta}{\mathcal X},\qquad
D_2=\frac{\gamma_{\rm eff}}{\mathcal X}
=\frac{\kappa}{\sigma+\bar n_q^2/\gamma}\quad(\gamma>0).
\end{equation}
The singular static susceptibility therefore keeps the soft mode gapless even at finite drag. In the joint weak-breaking limit $\gamma=\mathcal O(k^2)$, with the other coefficients finite, the leading dispersion is $\omega_\perp=-i(\gamma+\eta k^2)k^2/\mathcal X+\mathcal O(k^6)$. Electric inertia does not change either leading coefficient.

\noindent
\emph{Subleading shear damping.}---
At fixed $\gamma>0$, for $\chi=\mathcal X/k^2+\chi_0+\mathcal O(k^2)$, the frequency-independent contribution is
\begin{equation}\label{si:nc-axion-sigma-subleading}
\tilde{\gamma}_{\rm eff}(k)\chi^{-1}
=\frac{\gamma_{\rm eff}}{\mathcal X}k^2
+\left[\frac{\eta}{\mathcal X(1+\sigma\gamma/\bar n_q^2)^2}
-\frac{\gamma_{\rm eff}\chi_0}{\mathcal X^2}\right]k^4
+\mathcal O(k^6).
\end{equation}
This is not the complete $k^4$ coefficient since electric inertia and other frequency-dependent or higher-gradient terms can contribute at the same order. Replacing only $\gamma$ by $\gamma_{\rm eff}$ while leaving the $k^2$ part of the mobility unchanged is therefore sufficient only for the leading finite-drag diffusion coefficient.

\vspace{5pt}
\noindent
\emph{Longitudinal slow mode.}---
For $\partial_y=0$ and $a_y=0$, the same Rayleigh functional gives
$f_x=-\gamma u_x$. The scalar potential now enters the momentum balance,
\begin{equation}\label{si:nc-axion-longitudinal-momentum}
  \partial_t\delta P_x+\partial_x\delta\pi_{xx}
  =\bar n_q\partial_x\varphi-\gamma u_x.
\end{equation}
Static axion sources do no work, and frictional heating is quadratic
in the perturbations. We retain the source dictionary of
Eq.~\eqref{thermalEnergyDecomposition} in this purely dissipative extension.
Since $\partial_\mu K^\mu\equiv0$, Eq.~\eqref{heatCurrentDefinition} gives
\begin{equation}\label{si:nc-axion-thermal-cancellation}
  \partial_t h+\partial_x q^x
  =\partial_\mu\delta\mathcal E^\mu+\bar n_q\partial_t\varphi
  =-\bar n_q\partial_t\varphi+\bar n_q\partial_t\varphi=0.
\end{equation}

Heat continuity alone does not imply thermal decoupling.
Below the relaxation scales of the other longitudinal modes, we adopt
the reduced constitutive relations of Eq.~\eqref{thermalRelaxationConstitutive},
\begin{equation}\label{si:nc-axion-longitudinal-thermal}
  h=c_V(b)\delta T,\qquad q^x=-\kappa_T(b)\partial_x\delta T.
\end{equation}
This assumes that no independent $u_x$ or $F_{tx}$ term survives in
$q^x$ at leading order. The matched conductivity $\kappa_T(b)$ includes
both drag and gauge-field effects. For $c_V(b)>0$ and $\kappa_T(b)>0$,
we obtain
\begin{equation}\label{si:nc-axion-longitudinal-pole}
  \omega_{\rm thermal}(k)=-iD_T(b)k^2+\mathcal{O}(k^4),\qquad
  D_T(b)=\frac{\kappa_T(b)}{c_V(b)}.
\end{equation}
Drag can thus change the thermal diffusivity without opening a gap.
Additional independent couplings would require a coupled longitudinal analysis.


\subsection{Magnetic screening and shear relaxation}
\label{app:screening}

We now consider an independent deformation of the EFT that modifies the infrared structure of the static momentum susceptibility. While the linear axions introduced above generate momentum dissipation through the Rayleigh functional, magnetic screening modifies the equilibrium free energy and can be introduced even in the presence of exact translation symmetry.
This allows us to examine separately the roles of dissipation and static susceptibility in determining the shear dynamics.

A simple gauge-invariant realization of magnetic screening
is obtained by introducing a Stueckelberg field $\theta$
and adding the following term to the static free energy, 
\begin{equation}
\label{eq:screening-deformation}
\Delta\mathcal F
=\frac{\kappa m_M^2}{2}
\int d^2x\,
(a_i-\partial_i\theta)(a_i-\partial_i\theta),
\end{equation}
where the Stueckelberg field $\theta$ transforms as
$\theta\to\theta+\alpha$ under
$a_i\to a_i+\partial_i\alpha$.
For transverse fluctuations with $\mathbf k=k\hat x$,
the phase fluctuation decouples from $a_y$ at quadratic
order. Using $P_y=\bar n_q a_y$, the deformed transverse
free energy becomes
\begin{equation}
\label{eq:screened-free-energy}
\mathcal F_T
=\int d^2x\left[
\frac{(\partial_xP_y)^2+m_M^2P_y^2}{2\mathcal X}
-s_{P_y}P_y
\right],
\end{equation}
where $\mathcal X=\bar n_q^2/\kappa$.
The conjugate velocity and the static susceptibility are
therefore
\begin{equation}
\label{eq:screened-susceptibility}
\begin{aligned}
u_y&=\frac{1}{\mathcal X}
(m_M^2-\partial_x^2)P_y-s_{P_y},\qquad\qquad
\chi_{P_yP_y}(0,k)=\frac{\mathcal X}{k^2+m_M^2}.
\end{aligned}
\end{equation}
Retaining the Rayleigh functional in
Eq.~\eqref{si:nc-axion-shear-rayleigh} with $\sigma=0$ in this subsection, we obtain
\begin{equation}
\label{eq:screened-response}
\chi_{P_yP_y}(\omega,k)
=\frac{\gamma+\eta k^2}
{-i\omega+(\gamma+\eta k^2)(k^2+m_M^2)/\mathcal X}.
\end{equation}
The corresponding shear pole is
\begin{equation}
\label{eq:screened-shear-dispersion}
\omega_\perp
=-\frac{i}{\mathcal X}
(\gamma+\eta k^2)(k^2+m_M^2).
\end{equation}
In the translation-invariant limit, magnetic screening
converts shear subdiffusion into ordinary diffusion,
with $D_\eta=\eta m_M^2/\mathcal X$.
At finite drag, it instead generates a nonzero
relaxation rate
\begin{equation}
\label{eq:screened-shear-gap}
\Gamma
=\frac{\gamma m_M^2}{\mathcal X}
=\frac{\gamma}{\chi_{P_yP_y}(0,0)}.
\end{equation}

Interestingly, magnetic screening preserves the Bianchi
identity and hence the continuity equation
$\partial_t\Omega_P+\partial_xj_\Omega^x=0$.
However, the static vorticity susceptibility now vanishes
in the long-wavelength limit,
\begin{equation}
\label{eq:screened-vorticity-susceptibility}
\chi_{\Omega_P\Omega_P}(0,k)
=k^2\chi_{P_yP_y}(0,k)
=\frac{\mathcal X k^2}{k^2+m_M^2}.
\end{equation}
Moreover, in the absence of external sources, the
vorticity current becomes
\begin{equation}
\label{eq:screened-vorticity-current}
j_\Omega^x
=\Gamma P_y
-\frac{\gamma+\eta m_M^2}{\mathcal X}
\partial_x\Omega_P
+\frac{\eta}{\mathcal X}\partial_x^3\Omega_P.
\end{equation}
Since $P_y=\partial_x^{-1}\Omega_P$ at nonzero wave
number, the first term is nonlocal when expressed solely
in terms of $\Omega_P$.
The continuity equation is therefore compatible with
a finite relaxation gap.

Interestingly, momentum dissipation and magnetic screening
individually convert shear subdiffusion into diffusion,
despite their distinct physical origins.
The former modifies the dissipative kernel, whereas
the latter regularizes the static momentum susceptibility.
A finite shear gap,
$\Gamma=\gamma m_M^2/\mathcal X$,
arises only when both deformations are present within
this minimal EFT.

\vspace{5pt}
\noindent
\emph{Possible holographic realization.}---
A natural candidate for realizing magnetic screening
holographically is a massive deformation of the EMD model
in Eq.~\eqref{si:emd-axion-model-action} \cite{Jimenez-Alba:2014iia}
\begin{equation}
\Delta S=-\frac12\int d^4x\sqrt{-g}\,
W(\phi)(A_\mu-\partial_\mu\theta)
(A^\mu-\partial^\mu\theta),
\end{equation}
where $\theta$ is a bulk Stueckelberg field.
A particularly interesting choice is
$W(\phi)=m_A^2 e^{3\phi/\nu}$.
Evaluated on the undeformed Lifshitz background,
the resulting mass term and the spatial gradient term
in the transverse Maxwell equation enter with the same
radial weight, through the combination
$(k^2+m_A^2)r^{z-7}A_y$.
This suggests a possible holographic origin of the screened
susceptibility in Eq.~\eqref{eq:screened-susceptibility}.

It would be particularly interesting to investigate whether a massive deformation also restores propagating sound in the longitudinal channel, as suggested by the contrasting hydrodynamic spectra of EMD and Einstein--Proca Lifshitz holography~\cite{Andrade:2022irg}.
Establishing whether the emergence of sound and the restoration of shear diffusion are governed by a common inertial response requires a separate analysis of the longitudinal sector, which we leave for future work.

\subsection{Comparison with other fluids or plasmas}
At finite charge density, translation-invariant relativistic magnetohydrodynamics (MHD) in $(2+1)$ dimensions also exhibits transverse subdiffusion and longitudinal diffusion~\cite{Ahn:2022azl}.
In Table~\ref{tab:boost-fluid-comparison}, we compare the transverse responses among boost-invariant fluid without dynamical gauge field, boost-invariant plasma and boostless plasma. We take the wave vector along $x$ direction. Let $g_y$ denote the mechanical momentum density. In the relativistic plasma, the total momentum contains both mechanical and dynamical parts, i.e. $P_y=g_y+\bar n_q a_y$. 

\begin{table}[h!]
\centering
\small
\setlength{\tabcolsep}{0pt}
\renewcommand{\arraystretch}{1.23}
\begin{tabular*}{\linewidth}{@{\extracolsep{\fill}}lccc@{}}
\toprule
\makebox[.25\linewidth][l]{\textbf{Transverse response}}
 & \makebox[.245\linewidth]{\textbf{Boost-invariant fluid}}
 & \makebox[.245\linewidth]{\textbf{Boost-invariant plasma}}
 & \makebox[.245\linewidth]{\textbf{Boostless plasma}} \\
\midrule
Example & Relativistic fluid & Relativistic MHD & EMD Lifshitz model \\
Matter geometry & Lorentzian & Lorentzian & Aristotelian \\
Matter boost identity & $g_y=\mathcal E^y$ & $g_y=\mathcal E^y$ & None \\
Regular matter susceptibility
 & $\epsilon+p$
 & $\epsilon+p$
 & Model dependent \\
Transverse gauge field & Absent & Dynamical, unscreened & Dynamical, unscreened \\
Transverse momentum $P_y$
 & $g_y$
 & $g_y+\bar n_q a_y$
 & $\bar n_q a_y$ \\
\midrule
$\chi_{P_yP_y}(0,k)$ & $\chi_0+\mathcal{O}(k^2)$
 & $\mathcal X/k^2+\mathcal{O}(1)$ & $\mathcal X/k^2+\mathcal{O}(1)$ \\
$u_y/P_y$ & $1/\chi_0$ & $k^2/\mathcal X$ & $k^2/\mathcal X$ \\
$\Gamma_\perp$ at $\gamma=0$ & $\eta k^2/\chi_0$
 & $\eta k^4/\mathcal X$ & $\eta k^4/\mathcal X$ \\
$\Gamma_\perp$ at weak $\gamma>0$ & $\gamma/\chi_0$
 & $\gamma k^2/\mathcal X$ & $\gamma k^2/\mathcal X$ \\
\bottomrule
\hline\hline
\end{tabular*}
\caption{Shear relaxation in three systems. 
The first two examples use relativistic matter, where  the differences comes from whether the gauge field is external or dynamical. 
On the contrary, the 2nd and 3rd examples are both plasmas. The comparison between them indicates that, the low-energy transverse responses are dominated by internal dynamics while not sensitive to the boost symmetry. 
}
\label{tab:boost-fluid-comparison}
\end{table} 

In the last row, the decay rate  $\Gamma_\perp\propto \gamma k^2/\mathcal X$ is not a confirmed result for the relativistic MHD with momentum dissipation at $\gamma>0$. It is inferred from the the singular transverse momentum susceptibility and similar shear subdiffusive behaviors at $\gamma=0$.

\section{Einstein-Maxwell-dilaton Lifshitz model with axions}
\label{sec:emd-axion}

In this appendix, {\color{black}we show that EMD Lifshitz holography realizes
the low-energy dynamics of a strongly coupled boostless plasma.
A key feature of the holographic dictionary is that the leading
asymptotic mode of the bulk Maxwell field is tied to the boundary
geometric sources, leaving no independent external gauge-field
source in the transverse channel. The resulting boundary response
admits an effective description in terms of a dynamical $U(1)$
gauge field, as formulated in App.~\ref{app:eft}.
Remarkably, this structure emerges naturally from the Lifshitz
boundary conditions, without the additional mixed boundary
conditions employed in AdS holography~\cite{Ahn:2022azl}.}


We first derive the holographic dictionary for the momentum density and demonstrate that the singular static momentum susceptibility persists in the presence of explicit translation breaking. We then analytically determine the shear dispersion relations and the associated transport coefficients, together with the thermal diffusivity.

\subsection{Einstein-Maxwell-dilaton-axion model} 
We consider the Einstein-Maxwell-dilaton-axion(EMD-axion) holographic model with two dilaton-coupled axions. We focus on four bulk spacetime dimensions, with two boundary spatial dimensions and $1<z<2$. The Maxwell field couples to the dilaton to support the Lifshitz geometry. The bulk action is
\begin{equation}\label{si:emd-axion-model-action}
\begin{aligned}
S=\frac{1}{16\pi G}\int d^4x\,\sqrt{-g}\biggl[R-2\Lambda-\frac14e^{2\phi/\nu}F^2
-\frac12(\nabla\phi)^2-\frac12e^{\nu\phi}(\nabla\psi_I)^2\biggr].
\end{aligned}
\end{equation}
Here $g_{ab}$ is the bulk metric, $R$ is its Ricci scalar, $A_a$ is the Maxwell field, $\phi$ is the dilaton, and $\psi_I$ are the axions. Bulk tensor indices are denoted by $a,b$, and repeated axion indices $I=1,2$ are summed. In the action,
\bea
F_{ab}=\partial_aA_b-\partial_bA_a, ~~F^2=F_{ab}F^{ab},~~
(\nabla\phi)^2=g^{ab}\partial_a\phi\,\partial_b\phi,~~
(\nabla\psi_I)^2=\sum_{I=1}^{2}g^{ab}\partial_a\psi_I\,\partial_b\psi_I.
\eea
We set the curvature radius to unity and $16\pi G=1$. The couplings are
\begin{equation}\label{si:emd-axion-model-couplings}
\nu=\sqrt{z-1},\qquad 2\Lambda=-(z+1)(z+2).
\end{equation}

The Eoms are obtained from variational principles,
\begin{equation}\label{si:emd-axion-model-eom}
\begin{aligned}
R_{ab}-\frac12e^{2\phi/\nu}F_{ac}F_b{}^c-\frac12\partial_a\phi\,\partial_b\phi
-\frac12e^{\nu\phi}\partial_a\psi_I\,\partial_b\psi_I
-\frac12g_{ab}\biggl[R-2\Lambda-\frac14e^{2\phi/\nu}F^2-\frac12(\nabla\phi)^2-\frac12e^{\nu\phi}(\nabla\psi_I)^2\biggr]&=0,\\
\nabla_a\left(e^{2\phi/\nu}F^{ab}\right)&=0,\\
\nabla^2\phi-\frac{1}{2\nu}e^{2\phi/\nu}F^2-\frac\nu2e^{\nu\phi}(\nabla\psi_I)^2&=0,\\
\nabla_a\left(e^{\nu\phi}\nabla^a\psi_I\right)&=0.
\end{aligned}
\end{equation}
The last equation is satisfied independently for each axion in $x$ and $y$ directions. 

These equations give a homogeneous and isotropic black-brane solution,
\begin{equation}\label{si:emd-axion-model-metric}
ds^2=-r^{2z}f(r)dt^2+\frac{dr^2}{r^2f(r)}+r^2(dx^2+dy^2),
\end{equation}
with asymptotic metric exhibiting the Lifshitz scaling
\begin{equation}\label{si:emd-axion-model-scaling}
t\to c^zt,\qquad (x,y)\to c(x,y),\qquad r\to c^{-1}r,
\end{equation}
with $c>0$, in the UV $r\rightarrow\infty$. 
The background fields are
\begin{equation}\label{si:emd-axion-model-background}
\begin{aligned}
f(r)&=1-\frac{M}{r^{z+2}}+\frac{b^2}{2(z-2)r^{2z}},\qquad
A=A_t(r)dt,\qquad A_t(r)=\frac{q}{z+2}\left(r^{z+2}-r_h^{z+2}\right),\\
\phi(r)&=-2\nu\ln r,\qquad ~~~\psi_1=bx,\quad \psi_2=by.
\end{aligned}
\end{equation}
with 
\bea
q=\nu\sqrt{2(z+2)},\qquad M=r_h^{z+2}+\frac{b^2r_h^{2-z}}{2(z-2)}
\eea
The static linear axion sources explicitly break spatial translations, while their stress tensor remains homogeneous and isotropic. 

The horizon is at $r=r_h$ defined from $f(r_h)=0$. The Hawking temperature is
\begin{equation}\label{si:emd-axion-model-temperature}
T=\frac{r_h^z}{4\pi}\left(z+2-\frac{b^2}{2r_h^{2z}}\right),
\end{equation}
and we restrict to $T>0$. Removing the axion term from the action, or equivalently taking $\psi_I\equiv0$, it recovers the EMD Lifshitz model.

\subsection{Transverse fluctuations}
We choose the wave vector along $x$ without loss of generality in the boundary coordinates $(t,x,y)$. After  Fourier transformation,
\begin{equation}\label{si:emd-axion-transverse-ansatz}
\begin{aligned}
\delta g_{ab}(r,t,x)&=e^{-i\omega t+ikx}h_{ab}(r,\omega,k),\\
\delta A_a(r,t,x)&=e^{-i\omega t+ikx}A_a(r,\omega,k),\\
\delta\psi_2(r,t,x)&=e^{-i\omega t+ikx}\psi_y(r,\omega,k).
\end{aligned}
\end{equation}
We work in the radial gauge, i.e. $h_{ra}=A_r=0$, the odd sector under the combined reflection $y\to-y$, $\psi_2\to-\psi_2$ contains $(h_{ty},h_{xy},A_y,\psi_y)$. It decouples from the even sector including $\delta\phi$ and $\delta\psi_1$, which can be set to zero here. 

Linearizing Eq.~\eqref{si:emd-axion-model-eom} gives four second-order equations and one radial Einstein constraint:
\begin{subequations}\label{si:emd-axion-transverse-original}
\begin{align}
0&=h_{ty}^{\prime\prime}-\frac{z-1}{r}h_{ty}^{\prime}+\frac{2(z-2)}{r^2}h_{ty} -\left(\frac{k^2}{r^4f}+\frac{b^2}{r^{2z+2}f}\right)h_{ty}-\frac{k\omega}{r^4f}h_{xy} +qr^{z-3}A_y^{\prime}-\frac{ib\omega}{r^{2z}f}\psi_y, \label{si:emd-axion-transverse-original-ty}\\
0&=h_{xy}^{\prime\prime}+\left(\frac{z-1}{r}+\frac{f^{\prime}}f\right)h_{xy}^{\prime} +\left[\frac{\omega^2}{r^{2z+2}f^2}-\frac{2z}{r^2}-\frac{2f^{\prime}}{rf}-\frac{b^2}{r^{2z+2}f}\right]h_{xy} +\frac{k\omega}{r^{2z+2}f^2}h_{ty}+\frac{ibk}{r^{2z}f}\psi_y, \label{si:emd-axion-transverse-original-xy}\\
0&=A_y^{\prime\prime}+\left(\frac{z-3}{r}+\frac{f^{\prime}}f\right)A_y^{\prime} +\left(\frac{\omega^2}{r^{2z+2}f^2}-\frac{k^2}{r^4f}\right)A_y +\frac{qr^{1-z}}f\left(h_{ty}^{\prime}-\frac2r h_{ty}\right), \label{si:emd-axion-transverse-original-maxwell}\\
0&=\psi_y^{\prime\prime}+\left(\frac{5-z}{r}+\frac{f^{\prime}}f\right)\psi_y^{\prime} +\left(\frac{\omega^2}{r^{2z+2}f^2}-\frac{k^2}{r^4f}\right)\psi_y -\frac{ib\omega}{r^{2z+4}f^2}h_{ty}-\frac{ibk}{r^6f}h_{xy}, \label{si:emd-axion-transverse-original-axion}\\
0&=\omega(rh_{ty}^{\prime}-2h_{ty})+kr^{2z-1}f\left(h_{xy}^{\prime}-\frac2r h_{xy}\right) +\omega qr^{z-2}A_y+ib r^3f\psi_y^{\prime}. \label{si:emd-axion-transverse-original-constraint}
\end{align}
\end{subequations}

For further analysis, we introduce
\begin{equation}\label{si:emd-axion-transverse-rescaled-fields}
H=\frac{h_{ty}}{r^2},\qquad K=\frac{h_{xy}}{r^2},
\end{equation}
and
\begin{equation}\label{si:emd-axion-transverse-radial-combinations}
\mathcal Z=kH+\omega K,\qquad \mathcal P=r^{5-z}H^{\prime}+qA_y.
\end{equation}
Using the background relations $A_t^{\prime}=qr^{z+1}$, $e^{2\phi/\nu}=r^{-4}$, and $e^{\nu\phi}=r^{2-2z}$, the Eoms can be written as
\begin{subequations}\label{si:emd-axion-transverse-radial-system}
\begin{align}
\mathcal P^{\prime}&=\frac{r^{1-z}}f\left[k\mathcal Z+b r^{2-2z}(bH+i\omega\psi_y)\right],
\label{si:emd-axion-transverse-radial-p}\\
\left(r^{z+3}fK^{\prime}\right)^{\prime}&=-\frac{\omega r^{1-z}}f\mathcal Z+b r^{1-z}(bK-ik\psi_y),
\label{si:emd-axion-transverse-radial-s}\\
\left(r^{5-z}f\psi_y^{\prime}\right)^{\prime}&=\frac{i\omega r^{3-3z}}f(bH+i\omega\psi_y)+ik r^{1-z}(bK-ik\psi_y),
\label{si:emd-axion-transverse-radial-axion}\\
0&={}A_y^{\prime\prime}+\left(\frac{z-3}{r}+\frac{f^{\prime}}f\right)A_y^{\prime}+\left(\frac{\omega^2}{r^{2z+2}f^2}-\frac{k^2}{r^4f}-\frac{q^2}{r^2f}\right)A_y+\frac{q}{r^2f}\mathcal P,
\label{si:emd-axion-transverse-radial-maxwell}\\
0&={}\omega\mathcal P+kr^{z+3}fK^{\prime}+ib r^{5-z}f\psi_y^{\prime}.
\label{si:emd-axion-transverse-radial-constraint}
\end{align}
\end{subequations}
Together with $H^{\prime}=r^{z-5}(\mathcal P-qA_y)$, these equations close on $(H,K,A_y,\psi_y)$. The first three equations imply
\begin{equation}\label{si:emd-axion-transverse-constraint-propagation}
\partial_r\left(\omega\mathcal P+kr^{z+3}fK^{\prime}+ib r^{5-z}f\psi_y^{\prime}\right)=0,
\end{equation}
using $k(bH+i\omega\psi_y)+\omega(bK-ik\psi_y)=b\mathcal Z$, the radial Einstein constraint fixes this constant to zero. Under a residual transverse diffeomorphism $(\delta H,\delta K,\delta\psi_y)=(-i\omega,ik,b)\xi^y$. Thus $\mathcal Z$, $U_t=bH+i\omega\psi_y$ and $U_x=bK-ik\psi_y$ are invariant variables. 

\subsection{Holographic dictionary}
We focus on $1<z<2$ and keep $\omega$ and $k$ finite. In the absence of boost symmetry, the transverse momentum density and energy flux couple to distinct vielbein sources. To separate them, we reparametrize the bulk fluctuations as
\begin{equation}\label{si:emd-axion-dict-vielbein-fields}
\begin{aligned}
h_{ty}&=-r^{2z}v_1+r^2v_2,\qquad h_{xy}=r^2v_3,\\
A_y&=\alpha r^{z+2}v_1,\qquad
\alpha\equiv\sqrt{\frac{2(z-1)}{z+2}}=\frac{q}{z+2}.
\end{aligned}
\end{equation}
Using the source notation of Table~\ref{tab:nc-geometric-sources}, we define
\begin{equation}
\begin{aligned}
s_{E_y}&=\lim_{r\to\infty}v_1,\qquad s_{P_y}=\lim_{r\to\infty}v_2,\qquad
s_{\pi_{xy}}=\lim_{r\to\infty}v_3.
\end{aligned}
\end{equation}
These sources couple to the energy flux, momentum density, and shear stress, respectively. The leading transverse Maxwell source is constrained by $s_{E_y}$, rather than an independent current source. The additional independent transverse source is $s_\psi=\lim_{r\to\infty}\psi_y$ from the axion fluctuation. At linear order, the boundary coframes and axion source are
\begin{equation}\label{si:emd-axion-dict-sources}
\tau=dt+s_{E_y}dy,\qquad e^y=dy+s_{P_y}dt+s_{\pi_{xy}}dx,\qquad
\psi_2^{(0)}=by+s_\psi.
\end{equation}
Here $e^x=dx$, and $\psi_1^{(0)}=bx$ is unperturbed.

The variation of the renormalized on-shell action is,
\begin{equation}\label{si:emd-axion-dict-variation}
\delta S_{\rm ren}=\int d^3x\left[-\mathcal E^y\delta s_{E_y}+P_y\delta s_{P_y}+\pi^x{}_y\delta s_{\pi_{xy}}+\mathcal O_2\delta s_\psi\right].
\end{equation}
Here $\mathcal E^y,P_y,\pi^x{}_y,\mathcal O_2$ denote linear responses about the homogeneous background. Momentum and energy flux remain distinct operators.

With $H=-r^{2z-2}v_1+v_2$, $K=v_3$, and $q\alpha=2z-2$, the non-derivative terms proportional to $v_1$ cancel exactly in
\begin{equation}\label{si:emd-axion-dict-momentum-identity}
\mathcal P=r^{5-z}H^{\prime}+qA_y=-r^{z+3}v_1^{\prime}+r^{5-z}v_2^{\prime}.
\end{equation}
The right-hand side is the radial momentum conjugate to the geometric source $s_{P_y}$. The mixed geometry--Maxwell momentum dictionary and the transverse radial responses are therefore
\begin{equation}\label{si:emd-axion-dict-responses}
\begin{aligned}
P_y&=\left.\lim_{r\to\infty}\mathcal P\right|_{\mathrm{Ren}},\\
\pi^x{}_y&=-\left.\lim_{r\to\infty}r^{z+3}fK^{\prime}\right|_{\mathrm{Ren}},\\
\mathcal O_2&=-\left.\lim_{r\to\infty}r^{5-z}f\psi_y^{\prime}\right|_{\mathrm{Ren}}.
\end{aligned}
\end{equation}
The scalar sign follows from the outward canonical momentum of the axion action, $-\sqrt{-g}e^{\nu\phi}g^{rr}\psi_y^{\prime}=-r^{5-z}f\psi_y^{\prime}$. Here $\operatorname{Ren}$ includes axion-dependent counterterms. 

The axion term in the radial Einstein constraint breaks the boundary momentum conservation law. We take the equilibrium state on a flat boundary, Eq.~\eqref{si:emd-axion-transverse-radial-constraint} finally gives
\begin{equation}\label{si:emd-axion-dict-momentum-ward}
\begin{aligned}
\omega P_y-k\pi^x{}_y-ib\mathcal O_2&=0,
\end{aligned}
\end{equation}
which breaks the momentum conservation
\bea
\partial_tP_y+\partial_x\pi^x{}_y=b\mathcal O_2,
\eea
with the effective drag force
\bea
f_y=\mathcal O_I\partial_y\psi_I^{(0)}=b\mathcal O_2.
\eea
In physics, this indicates that the fixed axion background continues to exchange momentum with the fluid. At $b=0$, the scalar decouples from the transverse geometry--Maxwell sector and the Ward identity reduces to momentum conservation, $\omega P_y-k\pi^x{}_y=0$, or $\partial_tP_y+\partial_x\pi^x{}_y=0$.

Compared with our construction of EFT in NC geometry, this is precisely the transverse Ward identity in Eq.~\eqref{si:nc-axion-ward}, with $\partial_y\varphi=0$. It identifies the axion operator and its force. To obtain the dissipative fluid equation, match the low-frequency scalar response and shear stress to the constitutive relations of Eq.~\eqref{si:nc-axion-operator-response},
\begin{equation}\label{si:emd-axion-dict-drag-matching}
\mathcal O_2^{\rm diss}=-\lambda_\psi b u_y,\qquad
\pi^x{}_y=-\eta\partial_xu_y,\qquad
\gamma=\lambda_\psi b^2\geq0.
\end{equation}
Then $\partial_tP_y=(\eta\partial_x^2-\gamma)u_y$. To match the transports, we need to impose the infalling IR conditions and solve the holographic Green's functions.

\subsection{Relation between momentum density and gauge field}
\label{app:momentumgauge}
We derive the relation between the momentum density $P_y$ and gauge field $a_y$ at finite $\omega$ and finite $k$, for $1<z<2$. The background electric flux $q$ mixes the transverse Maxwell fluctuation with the momentum $\mathcal P=r^{5-z}H^{\prime}+qA_y$. Multiplying Eq.~\eqref{si:emd-axion-transverse-radial-maxwell} by $r^2f$ gives the UV equation
\begin{equation}\label{si:emd-axion-simple-maxwell}
\begin{aligned}
\mathcal D_zA_y+q\mathcal P=\text{radially decaying terms},~~~~~~\text{where}~~
\mathcal D_z\equiv r^2\partial_r^2+(z-3)r\partial_r-q^2.
\end{aligned}
\end{equation}
Here radially decaying terms vanish as $r\to\infty$ at fixed $(\omega,k,b)$.
With only the momentum source turned on, $s_{P_y}\neq0$ and $s_{E_y}=s_{\pi_{xy}}=s_\psi=0$, the coupled transverse equations give the following UV asymptotic expansion for $z\neq4/3$:\footnote{At $z=4/3$, the axion-induced source terms proportional to $r^{4-3z}$ become logarithmic. They are $B\ell$ in $\mathcal P$ and $(B/q)\ell$ in $A_y$, where $B=b^2s_{P_y}$ and $\ell=\log(r/r_\star)$. Here $r_\star$ fixes the logarithmic reference scale. Denoting the raw finite momentum coefficient by $P_y^{\rm raw}$, the UV Maxwell equation gives $P_y^{\rm raw}=qa_y+(6/5)B$. After subtracting the logarithmic source terms, we choose the finite local axion counterterm $S_{\rm fin}=-(3/5)\int d^3x\,(bs_{P_y}-\partial_t s_\psi)^2$. We do variations and set $s_\psi=0$, then $P_y=P_y^{\rm raw}-(6/5)B=qa_y$, without redefining $a_y$. }
\begin{equation}\label{si:emd-axion-simple-uv}
\begin{aligned}
A_y(r)&=\frac{qk^2s_{P_y}}{2z^2(2-z)}r^{2-z}+\frac{qb^2s_{P_y}}{2(2-z)(2z-1)(4-3z)}r^{4-3z}+a_y+\text{radially decaying terms},\\
\mathcal P(r)&=\frac{k^2s_{P_y}}{2-z}r^{2-z}+\frac{b^2s_{P_y}}{4-3z}r^{4-3z}+P_y+\text{radially decaying terms}.
\end{aligned}
\end{equation}
The radial source terms are fixed locally by the UV equations, while $a_y$ and $P_y$ are finite UV coefficients, with $P_y$ identified as the momentum density in the stated source-subtraction scheme. The $r^{4-3z}$ term is retained even when it decays. A vanishing axion source still allows a decaying bulk scalar response, but this does not affect the constant-term matching. For $z\neq4/3$, neither displayed source power is zero. Since $\mathcal D_z$ preserves radial powers and the remaining corrections decay, these source terms do not contribute to the constant part of the UV Maxwell equation, which gives
\begin{equation}\label{si:emd-axion-simple-finite-match}
-q^2a_y+qP_y=0.
\end{equation}
The momentum dictionary therefore yields, in the stated source-subtraction scheme,
\begin{equation}\label{si:emd-axion-simple-momentum}
P_y(\omega,k)=qa_y(\omega,k)=\bar n_q a_y(\omega,k).
\end{equation}
Here $a_y$ and $P_y$ may depend on the full $(\omega,k,b)$.

\subsection{Connection between gauge field and vielbein source $s_{P_y}$}
\label{app:gaugevielbein}
We consider the response of the gauge field $a_y$ to the geometric source $s_{P_y}$ in the static limit, which is necessary to obtain the static momentum susceptibility. So we set $\omega=0$, $s_{E_y}=s_{\pi_{xy}}=s_\psi=0$, and $k\neq0$ together with $s_{P_y}\neq 0$. The static system~\eqref{si:emd-axion-transverse-radial-system} separates into the momentum block $(H,A_y,\mathcal P)$ that is decoupled from $(K,\psi_y)$. We then take $K=\psi_y=0$ for simplicity. 

The Maxwell equation gives
\begin{equation}\label{si:emd-axion-static-flux-equations}
\left(r^{z-3}fA_y^{\prime}+qH\right)^{\prime}=k^2r^{z-7}A_y.
\end{equation}
\begin{itemize}
\item In the IR, the regular condition at horizon requires $H(r_h)=0$ since $H=h_{ty}/r^2$. Also, $r^{z-3}fA_y^{\prime}\to0$ since $f\rightarrow 0$.
\item In the UV, $H\to s_{P_y}$ and $r^{z-3}fA_y^{\prime}\to0$ by Eq.~\eqref{si:emd-axion-simple-uv}.
\end{itemize}
 Integrating from the horizon to the boundary yields
\begin{equation}\label{si:emd-axion-static-connection-exact}
q\,s_{P_y}(k)=k^2\int_{r_h}^{\infty}dr\,r^{z-7}A_y(r;0,k).
\end{equation}
The UV expansion ensures convergence. This identity is exact at finite $k$ and involves the full radial profile.

To extract the long-wavelength relation, one can expand the fluctuations as
\begin{equation}
\begin{aligned}
H(r;0,k)&=H^{(0)}(r)+k^2H^{(2)}(r)+\cdots,\\
A_y(r;0,k)&=A_y^{(0)}(r)+k^2A_y^{(2)}(r)+\cdots,\\
\mathcal P(r;0,k)&=\mathcal P^{(0)}(r)+k^2\mathcal P^{(2)}(r)+\cdots.
\end{aligned}
\end{equation}
Here the superscript $(0)$ denotes the $k^0$ term. At this order, the solutions are
\bea
H^{(0)}=0, ~~~~A_y^{(0)}=a_y, ~~~~\mathcal P^{(0)}
=qa_y. 
\eea
On the regular branch connected to this constant solution, 
\bea
A_y(r;0,k)=a_y+\mathcal{O}(k^2).
\eea
Substituting into Eq.~\eqref{si:emd-axion-static-connection-exact} gives 
\bea
q\,s_{P_y}=k^2a_y\int_{r_h}^{\infty}dr\,r^{z-7}+\mathcal{O}(k^4),
\eea
hence
\begin{equation}\label{si:emd-axion-static-connection-leading}
\begin{aligned}
s_{P_y}(k)&=\frac{\kappa_{{\rm EMD}}}q\,k^2a_y(0,k)
\left[1+O\!\left(\frac{k^2}{r_h^2}\right)\right],\qquad\qquad
\kappa_{{\rm EMD}}=\int_{r_h}^{\infty}dr\,r^{z-7}=\frac{r_h^{z-6}}{6-z}.
\end{aligned}
\end{equation}
{\color{black}
Since $e^y=dy+s_{P_y}dt$, the leading relation
$-\kappa_{\rm EMD}\partial_x^2a_y=q\,s_{P_y}$
reproduces the static stationarity equation of the NC
effective theory with $\bar n_q=q$.
Combining this result with
Eq.~\eqref{si:emd-axion-simple-momentum}, we obtain
\begin{equation}
\label{si:emd-static-momentum-susceptibility}
\chi_{PP}(0,k)=\frac{\mathcal X}{k^2}
+\mathcal O(k^0),\qquad
\mathcal X=\frac{q^2}{\kappa_{\rm EMD}}
=2(z-1)(z+2)(6-z)r_h^{6-z}.
\end{equation}
Remarkably, at fixed $r_h$ and $z$, the coefficient
$\mathcal X$ is independent of the strength of explicit
translation breaking.

In the translation-invariant limit ($b=0$), the shear
viscosity is $\eta=s/(4\pi)=r_h^2$.
The NC effective theory then predicts, according to
Eq.~\eqref{transverseShearSubdiffusion},
\begin{equation}
\label{si:emd-shear-subdiffusion}
D_4=\frac{\eta}{\mathcal X}
=\frac{\eta\kappa_{\rm EMD}}{q^2}
=\frac{r_h^{z-4}}{2(z-1)(z+2)(6-z)}.
\end{equation}
This expression agrees precisely with the subdiffusion
coefficient obtained independently from the matched
asymptotic expansion of the transverse bulk fluctuations
in Ref.~\cite{Liu:2026ggj}.}

\subsection{Dynamical matching of the electric coefficient $\vartheta$}
In this subsection, we finally demonstrate a dynamical matching between the electric coefficient $\vartheta$ in the NC effective field theory and the EMD--axion model. 
$\vartheta$ makes the energy current decay, which is irrelevant to the translational symmetry. 
We then set $b=0$ for simplicity, which is sufficient to illustrate the role of $\vartheta$ in homogeneous energy-flux relaxation.

We consider the transverse perturbations $(A_y,h_{ty},h_{xy})$ introduced above for $\psi_I\equiv 0$, and set $k=0$ while keeping $\omega\neq0$. Only the energy-flux source $s_{E_y}=\delta\tau_y$ is turned on, with the momentum, shear-stress fluctuation sources set to zero. The unsourced shear perturbation also decouples, leaving the coupled gauge and metric perturbations $(A_y,h_{ty})$. In radial gauge, write $\delta A_y=A_y(r)e^{-i\omega t}$ and $h_{ty}=r^2H_y(r)e^{-i\omega t}$. At $k=0$ and $\omega\neq0$, the Einstein constraint sets $\mathcal P=0$, hence $H_y^{\prime}=-qr^{z-5}A_y$. We are left with only one independent Maxwell equation 
\begin{equation}\label{si:emd-electric-opening-ode}
\begin{aligned}
{}A_y^{\prime\prime}+\left(\frac{z-3}{r}+\frac{f^{\prime}}f\right)A_y^{\prime}+\left(\frac{\omega^2}{r^{2z+2}f^2}-\frac{q^2}{r^2f}\right)A_y=0.
\end{aligned}
\end{equation}
Here $f=1-(r_h/r)^{z+2}$ and $q^2=2(z-1)(z+2)$. 

With the infalling condition at the horizon, write the boundary solution as 
\bea
A_y=A(\omega)\left(r^{z+2}+\cdots\right)+B(\omega)\left(r^{2-2z}+\cdots\right).
\eea
The leading Maxwell coefficient is related to the clock source, $A=\alpha s_{E_y}$ with $\alpha=q/(z+2)$, rather than to an independent particle-current source. In the joint source dictionary of Eq.~\eqref{si:emd-axion-dict-variation}, the response is $\delta\mathcal E^y=-3z\alpha B$. Consequently this infalling problem determines the retarded energy-flux two-point function, 
\begin{equation}\label{si:emd-electric-response}
\begin{aligned}
G^R_{\mathcal E^y\mathcal E^y}(\omega,0)
=\frac{\delta\mathcal E^y}{\delta s_{E_y}}=-3z\alpha^2\frac{B(\omega)}{A(\omega)},
\end{aligned}
\end{equation}
while not an independently sourced particle-current correlator. 
Based on this correlator, we defined the AC and DC energy conductivity as
\bea
\mathcal K_E(\omega)=-\frac{G^R_{\mathcal E^y\mathcal E^y}(\omega,0)}{i\omega},~~\kappa_E\equiv\lim_{\omega\to0}\mathcal K_E(\omega).
\eea

The energy flux follows from Eqs.~\eqref{couplingSR} and \eqref{thermalEnergyDecomposition}. Turning off the temperature perturbation, i.e. $\delta T=0$, removes the Fourier heat-flux term in Eq.~\eqref{thermalRelaxationConstitutive}. For the source-free homogeneous mode at $k=0$, Eq.~\eqref{longitudinalCurvatureConstraint} then gives the $y$ direction energy flux
\begin{equation}\label{si:emd-electric-nc-energy-inertia}
\delta\mathcal E^{y}=\bar\mu_{\rm th}\vartheta\partial_tF_{ty}.
\end{equation}
The dissipative constitutive relation in Eq.~\eqref{longitudinalCurrentDamping}, together with the intrinsic field equation defines the energy flux as
\begin{equation}\label{si:emd-electric-nc-energy-dissipation}
\delta\mathcal E^{y}=-\bar\mu_{\rm th}\sigma F_{ty}.
\end{equation}
These two relations imply
\begin{equation}\label{si:emd-electric-nc-current-decay}
\begin{aligned}
\vartheta\partial_t\delta\mathcal E^{y}+\sigma\delta\mathcal E^{y}&=0,
\end{aligned}
\end{equation}
leading to a gapped mode
\bea
\omega_{\rm decay}=-i\Gamma,\qquad \Gamma&=\frac{\sigma}{\vartheta}.
\eea
For $\vartheta,\sigma>0$, this is the homogeneous current-decay mode of Eq.~\eqref{thermalDiffusionEnergyCurrentDecay}. Here $\sigma$ is the intrinsic-current dissipative coefficient, distinct from the DC energy conductivity $\kappa_E$. 

To match the NC relaxation rate to the holographic response at finite $z$, we translate the equation of energy flux into the correlator
\begin{equation}\label{si:emd-electric-relaxation-response}
\begin{aligned}
\vartheta\partial_t\delta\mathcal E^{y}+\sigma\delta\mathcal E^{y}&=\sigma\kappa_E\partial_t s_{E_y},\qquad\qquad
\mathcal K_E(\omega)=\frac{\kappa_E}{1-i\omega\vartheta/\sigma}.
\end{aligned}
\end{equation}
This is a low-frequency (LF) response ansatz with the NC homogeneous decay equation. After series expansions in $\omega$
\begin{equation}\label{si:emd-electric-low-frequency-matching}
\begin{aligned}
G^R_{\mathcal E^y\mathcal E^y}(\omega,0)&=-i\omega\kappa_E+\omega^2\kappa_E\frac{\vartheta}{\sigma}+\mathcal{O}(\omega^3).
\end{aligned}
\end{equation}

Table~\ref{si-tab:emd-electric-gap-comparison} compares the single-relaxation-time prediction obtained from Eq.~\eqref{si:emd-electric-low-frequency-matching} with the independently computed zero-momentum QNM gap at $b=0$.
{\color{black}Here $\Gamma_{\text{QNM}}$ is numerical results of the quasi-normal modes, $\Gamma_{\text{LF}}$ is independently computed from low frequency expansion in Eq.\eqref{si:emd-electric-low-frequency-matching}. As $z\rightarrow 1$, this lowest gapped mode is very close to the hydrodynamic mode. The error is very small, indicating that the analytical result \eqref{si:emd-electric-relaxation-response} from the NC EFT describes this gapped excitation very well. As $z$ increases, the gap becomes larger and the error increases. This indicates that it is no longer appropriate to do the truncation to include only the hydrodynamic and the lowest gapped mode, since the interactions with higher excitations are non-negligible. }

\begin{table*}[h!]
\centering
\normalsize
\renewcommand{\arraystretch}{1.15}
\begin{tabular*}{\textwidth}{@{\extracolsep{\fill}}cccccc}
\hline\hline
$z$ & $\Gamma_{\rm QNM}$ & $\kappa_E$ & $\kappa_E\vartheta/\sigma$ & $\Gamma_{\rm LF}=\sigma/\vartheta$ & Err. (\%) \\
\hline
1.001 & 0.0020003 & 1500.5 & 750127.853 & 0.0020003 & 0.000242 \\
1.01 & 0.0200316 & 150.5 & 7511.325 & 0.0200364 & 0.024017 \\
1.05 & 0.1007379 & 30.5 & 301.021 & 0.1013217 & 0.579520 \\
1.10 & 0.2027035 & 15.5 & 74.791 & 0.2072453 & 2.240616 \\
1.30 & 0.6165378 & 5.5 & 7.470 & 0.7362736 & 19.420668 \\
1.50 & 1.0287177 & 3.5 & 2.120 & 1.6508806 & 60.479462 \\
\hline\hline
\end{tabular*}
\caption{Analytical and numerical comparison between the low-frequency estimate and the QNM relaxation rate for different values of $z$ from EMD-axion  holography.\label{si-tab:emd-electric-gap-comparison}}
\end{table*}

\newcommand{\XX}{\mathcal X}
\newcommand{\kb}{\kappa_B}
\newcommand{\PP}{\mathcal P}
\newcommand{\ssrc}{s_{P_y}}
\newcommand{\dd}{\mathrm d}
\newcommand{\im}{\mathrm i}
\newcommand{\eff}{\mathrm{eff}}
\newcommand{\openC}{\mathrm{oc}}
\newcommand{\rEn}{\mathrm{ren}}
\newcommand{\therm}{\mathrm{th}}
\newcommand{\sect}[2]{\section*{S#1.\texorpdfstring{\quad}{ }#2}}
\newcommand{\sub}[1]{\subsection*{#1}}
\newcommand{\ZZ}{\mathcal Z}
\newcommand{\SSf}{\mathcal S}
\newcommand{\LLf}{\mathcal L}
\newcommand{\VV}{\mathcal V}
\newcommand{\JJ}{\mathcal J}
\newcommand{\OO}{\mathcal O}

\subsection{Shear diffusion under translational breaking}
\label{si:emd-axion-shear-breaking}
We follow the inner--outer matching method of Ref.~\cite{Liu:2026ggj}, keeping $b>0$, $1<z<2$, and $T>0$ fixed. The frequency and momentum are initially independent small parameters, and their relative scaling will follow from the source-free condition. 
The boundary sources are $s_{E_y},s_{P_y},s_{\pi_{xy}},s_\psi$ of Eq.~\eqref{si:emd-axion-dict-sources}. Only $s_{P_y}$ is retained in the final response problem.

\textbf{Outer solution and UV data.}
At zeroth outer order in $\omega,k$, with the axion background retained, the Maxwell and Einstein equations, together with the axion constraint, give
\begin{equation}\label{si:emd-axion-shear-outer-equations}
\begin{aligned}
r^{z-3}fA_y^{\prime}+qH&=q s_{P_y},\\
(r^{5-z}H^{\prime})^{\prime}
-\frac{q^2r^{3-z}+b^2r^{3-3z}}fH
&=-\frac{q^2s_{P_y}r^{3-z}}f,\\
r^{5-z}f\psi_y^{(0)\prime}&=0.
\end{aligned}
\end{equation}
The first integration constant is identified from the UV condition. After the energy-flux source contribution is separated, $H\to s_{P_y}$ and $r^{z-3}fA_y^{\prime}\to0$. The general outer solution is
\begin{equation}\label{si:emd-axion-shear-general-outer}
\begin{aligned}
H_{\rm out}^{(0)}(r)&=-r^{2z-2}f(r)\left[
s_{E_y}+\int_r^\infty ds\,
\frac{\mathcal E^y-M(4-z)s_{P_y}-\dfrac{q^2s_{P_y}}{z+2}s^{z+2}}{s^{3z+1}f(s)^2}\right],\\
A_{y,\rm out}^{(0)}(r)&=\alpha s_{E_y}r^{z+2}+a_y
+\int_\infty^r ds\,
\frac{q s_{P_y}-q[H_{\rm out}^{(0)}(s)+s_{E_y}s^{2z-2}f(s)]}{s^{z-3}f(s)},\\
\psi_{y,\rm out}^{(0)}(r)&=s_\psi.
\end{aligned}
\end{equation}
Here $\alpha=q/(z+2)$. At fixed $b>0$, the zeroth-order radial Einstein constraint sets $\psi_y^{(0)\prime}=0$, so the axion solution contains only its source $s_\psi$ and no independent response constant at this order. We set $s_\psi=0$ below.
The nontrivial axion response first enters at $\mathcal{O}(\omega)$. For $s_{P_y}\neq0$, the integral for $A_y$ can generate source-induced growing powers of $r$ (or a logarithm at $z=4/3$), as in Eq.~\eqref{si:emd-axion-simple-uv}. 
We will set $s_{P_y}=0$ to compute the QNMs, so this integral is UV convergent and its independent constant term is $a_y$.

\textbf{Inner solution and IR data.}
Near the horizon, $(r-r_h)/r_h\ll1$, the physical infalling solution in radial gauge is
\begin{equation}\label{si:emd-axion-shear-inner}
\begin{aligned}
H_{\rm in}&=(r-r_h)[h_1+\mathcal{O}(r-r_h)]\exp\!\left[-\frac{i\omega}{4\pi T}\ln(r-r_h)\right],\\
A_{y,\rm in}&=[A_{y,h}+\mathcal{O}(r-r_h)]\exp\!\left[-\frac{i\omega}{4\pi T}\ln(r-r_h)\right],\\
\psi_{y,\rm in}&=[\psi_{y,h}+\mathcal{O}(r-r_h)]\exp\!\left[-\frac{i\omega}{4\pi T}\ln(r-r_h)\right].
\end{aligned}
\end{equation}
Here $4\pi T=r_h^{z+1}f_h^{\prime}$, and the subscript $h$ denotes the leading regular coefficient. The brackets are regular power series in $r-r_h$, whose higher coefficients are determined recursively by the radial equations. The leading coefficients obey
\begin{equation}\label{si:emd-axion-shear-inner-constraint}
\begin{aligned}
\mathcal P_h-ik r_h^2K_h+br_h^{4-2z}\psi_{y,h}&=0,~~~ \Rightarrow~~~
h_1=\frac{r_h^{z-5}}{1-\dfrac{i\omega}{4\pi T}}(\mathcal P_h-qA_{y,h}).
\end{aligned}
\end{equation}

\textbf{Matching.}
We do matching in the regime defined as $\max\{|\omega|/(2\pi T),|k|/(2\pi T)^{1/z}\}\ll(r-r_h)/r_h\ll1$. Following Ref.~\cite{Liu:2026ggj}, the IR solutions expand into regular and logarithmic terms as
\begin{equation}
\begin{aligned}
H_{\rm in}&=(r-r_h)h_1\left[1-\frac{i\omega}{4\pi T}\ln(r-r_h)+\cdots\right],\\
A_{y,\rm in}&=A_{y,h}-\frac{i\omega}{4\pi T}\ln(r-r_h)A_{y,h}+\cdots,\\
\psi_{y,\rm in}&=\psi_{y,h}-\frac{i\omega}{4\pi T}\ln(r-r_h)\psi_{y,h}+\cdots.
\end{aligned}
\end{equation}
Set $s_{E_y}=s_{\pi_{xy}}=s_\psi=0$. The matching to zeroth-order in $\omega$ and $k$ gives $H^{(0)}=\psi_{y,\rm out}^{(0)}=0$ and $A_y^{(0)}=a_y$. Retaining the first $\mathcal{O}(\omega)$ and $\mathcal{O}(k^2)$ terms, the UV integral solutions expand near the horizon as
\begin{equation}\label{si:emd-axion-shear-maxwell-matching}
\begin{aligned}
H_{\rm out}&=H_*+\cdots,\\
A_{y,\rm out}&=a_y+\mathcal{O}(\omega,k^2)+\frac{qs_{P_y}-\kappa_{\rm EMD}k^2a_y-qH_*}{r_h^{z-3}f_h^{\prime}}\ln(r-r_h)+\cdots,\\
\psi_{y,\rm out}&=\mathcal{O}(\omega)+\frac{i\omega qa_y}{b r_h^{5-z}f_h^{\prime}}\ln(r-r_h)+\cdots.
\end{aligned}
\end{equation}
Here $H_*$ is the regular constant term of the outer expansion, $\kappa_{\rm EMD}=\int_{r_h}^{\infty}ds\,s^{z-7}=r_h^{z-6}/(6-z)$, and the ellipses omit higher orders and terms vanishing as $r\to r_h$. The displayed $\mathcal{O}(\omega)$ term in $\psi_y$ is regular.
Matching the $A_y$ regular and logarithmic terms, the scalar logarithm, and the regular term of $bH+i\omega\psi_y$ gives, at the retained order,
\begin{equation}\label{si:emd-axion-shear-source-matching}
\begin{aligned}
A_{y,h}&=a_y+\mathcal{O}(\omega,k^2),\qquad \psi_{y,h}=-\frac{qa_y}{br_h^{4-2z}},\\
H_*&=-\frac{i\omega qa_y}{\gamma_h},\\
qs_{P_y}&=\left[\kappa_{\rm EMD}k^2-i\omega\left(Z_h+\frac{q^2}{\gamma_h}\right)\right]a_y+\mathcal{O}(\omega^2,\omega k^2,k^4).
\end{aligned}
\end{equation}
Here $\gamma_h=b^2r_h^{4-2z}$ and $Z_h=r_h^{-4}$.

\textbf{Diffusive pole.}
For a nontrivial source-free solution, set $s_{P_y}=0$ with $a_y\neq0$ in Eq.~\eqref{si:emd-axion-shear-source-matching}. The matching condition itself fixes $\omega=\mathcal{O}(k^2)$ and gives
\begin{equation}\label{si:emd-axion-shear-diffusion}
\begin{aligned}
\omega_\perp&=-iD_2(b)k^2+\mathcal \mathcal{O}(k^4),\qquad\qquad
D_2(b)=\frac{\kappa_{\rm EMD}}{Z_h+q^2/\gamma_h}
=\frac{r_h^{z-2}}{6-z}\frac{b^2}{b^2+2(z-1)(z+2)r_h^{2z}}.
\end{aligned}
\end{equation}
The leading momentum response and its NC parametrization are
\begin{equation}\label{si:emd-axion-shear-retarded-response}
\chi^R_{PP}(\omega,k)\simeq
\frac{q^2}{\kappa_{\rm EMD}k^2-i\omega(Z_h+q^2/\gamma_h)},
\end{equation}
\begin{equation}\label{si:emd-axion-shear-effective-drag}
D_2=\frac{\gamma_{\rm eff}}{\mathcal X},\qquad
\mathcal X=\frac{q^2}{\kappa_{\rm EMD}},\qquad
\gamma_{\rm eff}=\frac{q^2\gamma_h}{q^2+Z_h\gamma_h}.
\end{equation}
{\color{black}The last equality can be written as $\frac{1}{\gamma}_{\rm eff}=\frac{1}{\gamma_h}+\frac{Z_h}{q^2}$.} 
Both the Maxwell and axion contributions to the ingoing response are required at finite $b$. The effective drag reduces to $\gamma_h$ at weak breaking, but is not the bare horizon drag at general $b$. For $z=3/2$ and $r_h=1$, $D_2(b)=4b^2/[9(7+2b^2)]$ and $D_2(1)=4/81$.

\subsection{Heat transport}
\label{app:heat}
We compute the thermal transport \cite{Donos:2014cya,Langley:2018msz} and then compare with the longitudinal thermal diffusion constant. 
At fixed electric flux $q$, axion strength $b$ and boundary volume, the heat capacity is $c_V=T(\partial s/\partial T)_{q,b}$. Using the horizon entropy density $s=4\pi r_h^2$ and the temperature in Eq.~\eqref{si:emd-axion-model-temperature}, we obtain the heat capacity
\begin{equation}\label{si:emd-axion-heat-capacity}
\begin{aligned}
c_V&=T\frac{\partial s/\partial r_h}{(\partial T/\partial r_h)_{q,b}}
=\frac{8\pi r_h^2}{z}
\frac{z+2-b^2/(2r_h^{2z})}{z+2+b^2/(2r_h^{2z})}.
\end{aligned}
\end{equation}

The thermal conductivity $\kappa_T$ is evaluated at vanishing electric current $J^x=0$. Let $v_h$ be the horizon velocity and $E$ the induced electric field enforcing this condition. Horizon regularity and the DC radial constraints give
\begin{equation}\label{si:emd-axion-heat-horizon-constraints}
J^x=qv_h+Z_hE=0,\qquad
\gamma_hv_h=qE-s\partial_xT,\qquad Q^x=Ts v_h,
\end{equation}
where $Z_h=e^{2\phi_h/\nu}=r_h^{-4}$ and $\gamma_h=b^2e^{\nu\phi_h}r_h^2=b^2r_h^{4-2z}$. Eliminating $E$ and $v_h$ yields $Q^x=-\kappa_T\partial_xT$, with the thermal conductivity
\begin{equation}\label{si:emd-axion-thermal-conductivity}
\kappa_T=\frac{Ts^2}{\gamma_h+q^2/Z_h}
=\frac{16\pi^2T}{q^2+b^2/r_h^{2z}} .
\end{equation}

Combining Eqs.~\eqref{si:emd-axion-heat-capacity} and \eqref{si:emd-axion-thermal-conductivity}, the thermal diffusivity is
\begin{equation}\label{si:emd-axion-thermal-diffusivity}
D_T=\frac{\kappa_T}{c_V}
=\frac{z r_h^{z-2}}{2}
\frac{z+2+b^2/(2r_h^{2z})}{q^2+b^2/r_h^{2z}} .
\end{equation}
For $z=3/2$ and $r_h=1$, this gives $D_T=3(7+b^2)/[4(7+2b^2)]$. The analytical curves compared with the numerical longitudinal QNMs in the top panel of Fig.~\ref{fig:thermaldiffusion} use this $D_T$ in $\omega_\parallel=-iD_Tk^2$.

\end{document}